\documentclass[10pt,conference]{IEEEtran}

\usepackage{cite}
\usepackage{amsmath,amssymb,amsfonts}
\usepackage{algorithmic}
\usepackage{graphicx}
\usepackage{textcomp}
\usepackage[table,dvipsnames]{xcolor}
\usepackage[hyphens]{url}
\usepackage{fancyhdr}
\usepackage{hyperref}
\usepackage{booktabs}
\usepackage{makecell}
\usepackage{multirow}
\usepackage{fancybox}

\usepackage{import}
\usepackage{algorithm}
\usepackage{booktabs}
\usepackage{morefloats}
\usepackage[caption=false,font=footnotesize]{subfig}
\usepackage[acronym]{glossaries}
\usepackage{xspace}

\makeatletter
\def\@IEEEtablecaptionsepspace{\vskip 1pt\relax}
\makeatother

\newcommand{\TradeoffMidPPL}{{1.03$\times$}}
\newcommand{\TradeoffMidEDP}{{0.49$\times$}}
\newcommand{\TradeoffEDPGain}{{2.0$\times$}}
\newcommand{\TradeoffLlamaPPL}{{1.09$\times$}}
\newcommand{\TradeoffLlamaEnergy}{{0.54$\times$}}
\newcommand{\TradeoffLlamaEDP}{{0.50$\times$}}
\newcommand{\TradeoffIntSixEnergy}{{0.66--0.69$\times$}}
\newcommand{\TradeoffIntFourXfp}{{1.28$\times$}}
\newcommand{\TradeoffIntMixXfp}{{1.05--1.12$\times$}}
\newcommand{\TradeoffIntMixGroupXfp}{{1.01--1.05$\times$}}
\newcommand{\TradeoffPaynVsIntMixEnergy}{{27--36\%}}
\newcommand{\TradeoffPaynVsIntSixEnergy}{{19--24\%}}
\newcommand{\TradeoffPaynVsIntSixEDP}{{4--18\%}}
\newcommand{\TradeoffPaynMidXfp}{{1.03--1.09$\times$}}
\newcommand{\TradeoffPaynLowXfp}{{1.06--1.15$\times$}}
\newcommand{\TradeoffPaynVsIntSixEnergyAll}{{25--35\%}}
\newcommand{\TradeoffPaynVsIntSixEDPAll}{{22--48\%}}
\newcommand{\TradeoffPaynVsIntSixEdtwop}{{20--59\%}}
\newcommand{\TradeoffPaynVsIntSixPPL}{{4--14\%}}
\newcommand{\TradeoffIntSevenVsSixPPL}{{0.5--0.8\%}}
\newcommand{\TradeoffIntSevenVsSixEnergy}{{17--20\%}}
\newcommand{\TradeoffPaynVsIntSevenEnergy}{{37--44\%}}
\newcommand{\TradeoffPaynVsIntSevenEDP}{{45--61\%}}
\newcommand{\TradeoffPaynVsIntSevenEdtwop}{{52--73\%}}
\newcommand{\TradeoffPaynVsIntSevenPPL}{{4--15\%}}

\newcommand{\PrepGPUHours}{1.9--15.3}
\newcommand{\PhaseOneGPUHours}{1.3--1.6}
\newcommand{\PhaseTwoEvals}{220}
\newcommand{\PhaseTwoGPUHours}{5.5--21.9}

\newcommand{\LlmSweepWins}{16}
\newcommand{\LlmComputeReduxRange}{{60--74\%}}
\newcommand{\LlmComputeReduxFourB}{{68\%}}
\newcommand{\LlmComputeReduxLlama}{{61\%}}
\newcommand{\LlmComputeReduxFourteenB}{{74\%}}
\newcommand{\LlmComputeReduxThirtyB}{{60\%}}
\newcommand{\LlmMPMeanGainAtOneNinetyTwo}{{1.3\%}}
\newcommand{\LlmMPMeanGainAtOneTwentyEight}{{7.3\%}}
\newcommand{\LlmMPMeanGainAtNinetySix}{{12.8\%}}
\newcommand{\LlmMPMeanGainAtSixtyFour}{{31.2\%}}
\newcommand{\LlmSelPremiumMax}{{0.31\%}}
\newcommand{\LlmShiftXfpCFour}{{1.062$\times$}}
\newcommand{\LlmShiftXfpCtx}{{1.059$\times$}}
\newcommand{\LlmShiftGainCFour}{{12.1\%}}
\newcommand{\LlmShiftGainCtx}{{12.9\%}}
\newcommand{\LlmArcMinXfp}{{0.957$\times$}}
\newcommand{\LlmArcGainRange}{{1.4--23.1\%}}

\newcommand{\VitSixUni}{77.89\%}
\newcommand{\VitSixMp}{81.69\%}
\newcommand{\VitSixUniMask}{80.84\%}
\newcommand{\VitSixPayn}{83.45\%}

\newcommand{\CnnSixUni}{13.79\%}
\newcommand{\CnnSixMp}{49.04\%}
\newcommand{\CnnSixUniMask}{33.17\%}
\newcommand{\CnnSixPayn}{51.35\%}

\newcommand{\DitSatLen}{6.58}
\newcommand{\DitCliffFactor}{19$\times$}
\newcommand{\DitCalibAtCliff}{31\%}

\newcommand{\WmMpGainMax}{$+0.43$\,dB}

\newcommand{\SigmaSample}{512}
\newcommand{\WindowLen}{2048}

\newcommand{\AslChoices}{9}

\newcommand{\TechNode}{TSMC 22\,nm}

\newcommand{\IntShareHTwenty}{{18--21\%}}
\newcommand{\PaynVsAttn}{{0.6--1.3\%}}

\newcommand{\LadderGapSixteen}{{0.15\%}}
\newcommand{\LadderGapFive}{{2.3\%}}
\newcommand{\LadderGapTwo}{{85\%}}
\newcommand{\LadderGapMax}{{262\%}}

\newcommand{\RepackIdxShare}{{1.0\%}}
\newcommand{\RepackActStage}{{10.5\,KiB}}
\newcommand{\RepackPsumStage}{{8\,KiB}}
\newcommand{\RepackDrainIdx}{{144\,B}}
\newcommand{\RepackSram}{{18.6\,KiB}}
\newcommand{\RepackSramShare}{{1.6\%}}
\newcommand{\RepackEnergyAll}{{0.26--0.56\%}}

\newcommand{\BwLatencyVsWsix}{{0.80--0.89$\times$}}
\newcommand{\BwEnergyVsWsix}{{0.65--0.71$\times$}}

\newacronym{sc}{SC}{stochastic computing}
\newacronym{dit}{DiT}{diffusion transformer}
\newacronym{dnn}{DNN}{deep neural network}
\newacronym{cnn}{CNN}{convolutional neural network}
\newacronym{mlp}{MLP}{multilayer perceptron}
\newacronym{mac}{MAC}{multiply-accumulate}
\newacronym{sng}{SNG}{stochastic number generator}
\newacronym{rng}{RNG}{random number generator}
\newacronym{ptq}{PTQ}{post-training quantization}
\newacronym{awq}{AWQ}{activation-aware weight quantization}
\newacronym{rtl}{RTL}{register-transfer level}
\newacronym{pe}{PE}{processing element}
\newacronym{swap}{SWaP}{size, weight, and power}
\newacronym{topsw}{TOPS/W}{tera-operations per second per watt}
\newacronym{kid}{KID}{kernel inception distance}
\newacronym{fid}{FID}{Fr\'echet inception distance}
\newacronym{psnr}{PSNR}{peak signal-to-noise ratio}
\newacronym{ssim}{SSIM}{structural similarity}
\newacronym{gemm}{GEMM}{general matrix multiply}
\newacronym{cbsg}{C-BSG}{conditional bit-stream generation}
\newacronym{scc}{SCC}{stochastic cross-correlation}
\newacronym{soc}{SoC}{system-on-chip}
\newacronym{moe}{MoE}{mixture-of-experts}
\newacronym{asl}{ASL}{adjustable sequence length}
\newacronym{edp}{EDP}{energy-delay product}
\newacronym{ed2p}{ED$^2$P}{energy-delay-squared product}
\newacronym{ai}{AI}{artificial intelligence}
\makeglossaries
\glsdisablehyper

\newcommand{\sysname}{PaYN\xspace}

\title{Precision As You Need:\\A Stochastic-Computing Mixture-of-Precision Neural Network Accelerator}

\hypersetup{
  pdftitle={Precision As You Need: A Stochastic-Computing Mixture-of-Precision Neural Network Accelerator},
  pdfauthor={Haoran Jin, Barry Lyu, Kangqi Zhang, Jirong Yang, Soren Walther, Jonathan Postelnik,
    Qiuyi Ding, Justin Shin, Cheng Chiu, Aaron Xiong, Nathan Bleier}
}

\author{%
  \IEEEauthorblockN{Haoran Jin\textsuperscript{*,$\dagger$}, Barry Lyu\textsuperscript{*,$\dagger$},
    Kangqi Zhang, Jirong Yang, Soren Walther, Jonathan Postelnik, \\
    Qiuyi Ding, Justin Shin, Cheng Chiu, Aaron Xiong, Nathan Bleier}
  \IEEEauthorblockA{Department of Electrical Engineering and Computer Science, University of Michigan \\
    \{allenjin, barrylyu, zhkangqi, yjrcs, swalther, postelj, dingqy, eshinj, ccchiu, aaaronx, nbleier\}@umich.edu}%
}

\fancypagestyle{arxivfirstpage}{%
  \fancyhf{}%
  \fancyfoot[C]{\parbox[c]{\textwidth}{\scriptsize
    \copyright~2027 IEEE. Personal use of this material is permitted. Permission from IEEE must be
    obtained for all other uses, in any current or future media, including reprinting/republishing
    this material for advertising or promotional purposes, creating new collective works, for resale
    or redistribution to servers or lists, or reuse of any copyrighted component of this work in
    other works.}}%
}

\begin{document}
\maketitle
\thispagestyle{arxivfirstpage}
\pagestyle{plain}

\begingroup
  \renewcommand{\thefootnote}{\fnsymbol{footnote}}
  \footnotetext[1]{Equal contribution.}
  \footnotetext[2]{Corresponding authors: Haoran Jin (\texttt{allenjin@umich.edu}) and\\
    Barry Lyu (\texttt{barrylyu@umich.edu}).}
\endgroup

\begin{abstract}
Arithmetic precision is a primary lever for saving energy and reducing latency
in \gls{dnn} inference, but on conventional binary hardware it is a spatial resource: every
supported width needs its own compute unit, so accelerators expose only a few
coarse precision levels and fine-grained mixed precision stays out of reach.
We present \sysname{}, an algorithm--hardware co-design that makes precision
temporal through \gls{sc}, which encodes a value in the density of a bit stream
and multiplies two streams with a single gate.  Precision becomes how long a
stream runs: one datapath exposes 128 selectable stream lengths, and every
computation group can take its own.
At the algorithm level, a two-phase offline calibration allocates stream length
per group under a compute budget---first from measured
reconstruction error, then fine-tuned against end-to-end loss---and emits a
compact threshold table from which inference selects each group's length using a
cheap operand statistic with no retraining and no online search.
At the hardware level, \sysname{} formalizes and expands the design space of the
\gls{sc} systolic array, and restructures the array to amortize the
stream-staging registers and per-stream accumulators that dominate prior
\gls{sc} designs; the array terminates each group's stream at its selected
length.
Implemented at the \acrlong{rtl} in \TechNode{} and evaluated across convolutional, diffusion, world-model, and language workloads, \sysname{} improves perplexity over uniform \gls{sc} at every {matched target} on language models.
Holding perplexity within 1.10$\times$ of FP16, it cuts stream compute by \LlmComputeReduxRange{}.
{On 14B, at} \TradeoffMidPPL{} of FP16, {it reaches a} \TradeoffEDPGain{} \gls{edp} reduction
over a binary-parallel INT8 array.
{At 6.58 bits, it spends \TradeoffPaynVsIntSixEnergy{} less energy than a W6A6 integer array on all four language models, at \TradeoffPaynMidXfp{} of FP16 perplexity.}
\end{abstract}


\glsresetall

\section{Introduction}
\label{sec:intro}

\begin{figure}[t]
  \centering
  \includegraphics[width=\linewidth]{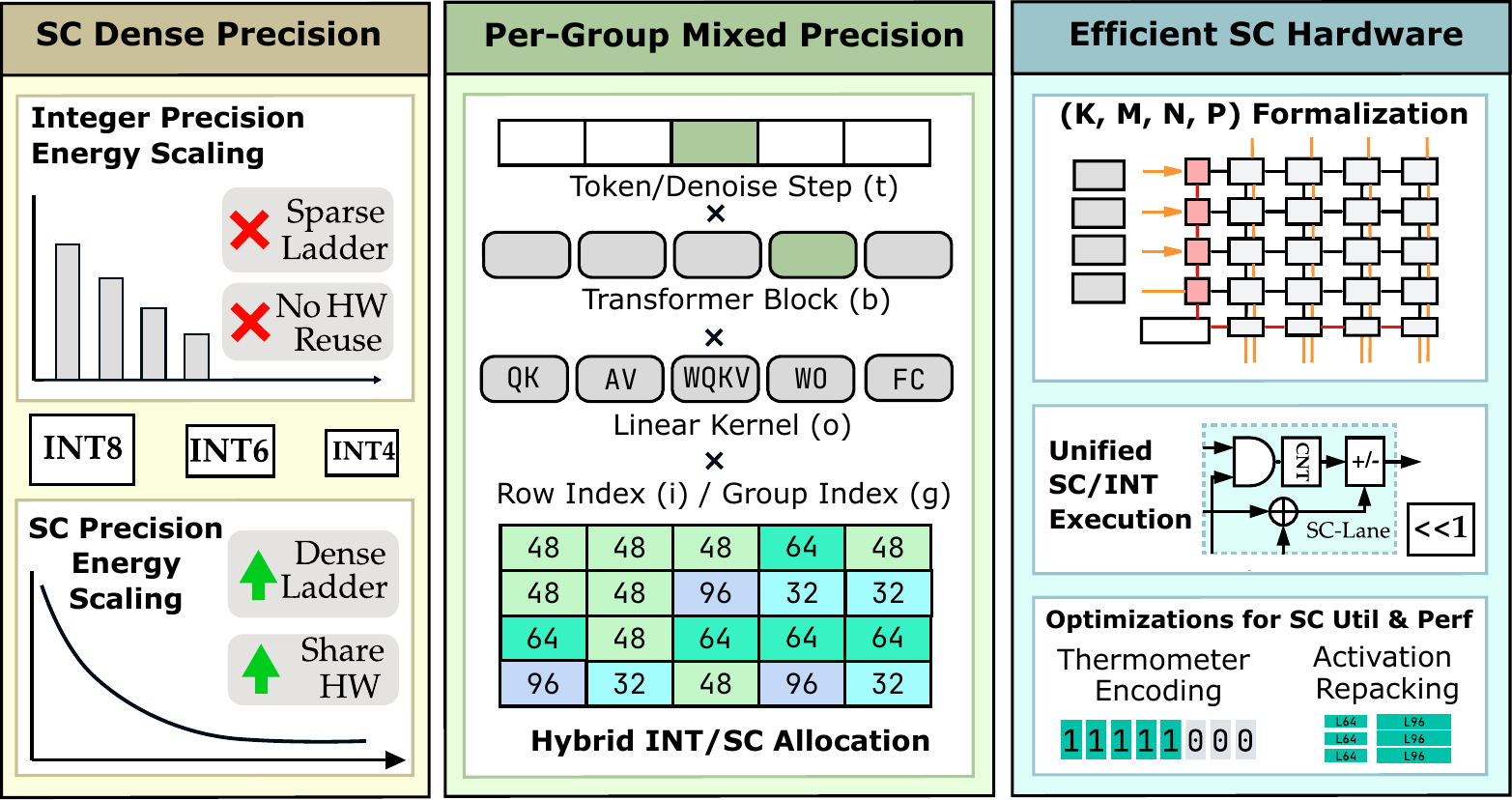}
  \caption{\textbf{Precision, densely.}
  Bit-parallel binary accelerators expose a few exponentially spaced precision levels, each with dedicated hardware; \sysname{} uses stochastic computing to place a different, arbitrary stream length on every group at runtime, on one datapath.}
  \label{fig:teaser}
\end{figure}

Deploying a \gls{dnn} means holding an end-task quality bar at the least cost in energy, power, latency, or silicon area---whichever the platform makes scarce~\cite{chen2017eyeriss,sze2017efficient,leiserson2020room}.
Arithmetic precision is the lever, since the energy and physical area of a
\gls{mac} operation both fall at lower precisions~\cite{horowitz2014energy,sze2017efficient}.
\Gls{ptq} performs this exchange without retraining, mapping pretrained weights
and/or activations to low-precision representations from a small calibration
set~\cite{olaccel,jacob2018quantization,nagel2021whitepaper}. Its basic form is uniform: one precision for every
computation group, row, or tensor in the model~\cite{jacob2018quantization,frantar2023gptq}. That overpays, because groups do
not contribute equally to output error~\cite{dettmers2022llmint8,dong2020hawqv2}. Mixed precision instead assigns a level
per group,
spending bits where error propagates and withholding them where it does not,
reaching a lower \gls{mac} cost at the same quality bound~\cite{bitfusion,wang2019haq,ant}. The
finer the granularity at which levels may differ, and the denser the ladder they
are drawn from, the more of this imbalance an allocation can exploit~\cite{zhao2024atom,rouhani2023mx}.

The precision ladder, however, is set by the hardware.  It stays coarse because
precision in bit-parallel hardware is \emph{spatial}: the datapath instantiates a
dedicated compute unit for every width it supports~\cite{tpu,tensorcore,bitfusion}, so few widths can coexist
and each additional one costs area and control~\cite{ant,bitblade}.  Bit-serial designs reach finer
mixed precision by reusing one datapath across widths and can adapt per group,
but their operating points are still whole integer bit
widths~\cite{stripes,unpu,bitfusion,bitblade,chen2025bitmod}: a group may find INT5 too little and INT6 too much, and must
round up to precision it doesn't have to use.

We revisit \gls{sc}~\cite{gaines1969,alaghi2013survey}, moving precision out of
the coarse spatial domain into the dense temporal one. \Gls{sc} encodes a value in the
density of ones in a bit stream, so a multiply becomes a single gate on two
streams~\cite{alaghi2013survey}. Precision is then how long a stream runs: stopping a group's
stream early yields a cheaper result from the same gates, at a cost
proportional to the cycles it ran. Together, these properties are not offered by conventional integer datapaths.
Precision is \textbf{dense}: every one of the 128 stream lengths the hardware
exposes is a legal operating point, including non-power-of-two lengths and
effective widths that fall between two integer bit widths. Precision is
\textbf{shared}: because every length runs on the same gates, each computation
group can take its own length with no precision-specific components, so
granularity is limited only by how finely groups are defined. And precision is
\textbf{efficient}: the multiply is one gate rather than a width-scaled array of
partial-product adders~\cite{ugemm,usystolic,cambriconu}.
Prior work confirms that \gls{sc} preserves task accuracy on convolutional and
transformer models~\cite{scconv_ren,bleier2021printedscnn,xie2024ascendaccurateefficientendtoend,wang2025asl}, but mostly treats it as a
fixed-precision substrate.

Using \gls{sc} as a mixed-precision quantizer
raises two problems. The allocation
must choose a length for every group, and the array must support fine-grained mixed precision while remaining efficient.

\noindent\textbf{Software challenge.} The search space is enormous. A 2048-token Qwen3-4B~\cite{yang2025qwen3} inference contains $20{,}054{,}016$
computation groups, and each may take any of the 128 stream lengths the hardware
supports, giving $128^{20{,}054{,}016}\approx10^{4.23\times10^{7}}$ assignments
for a single inference (Section~\ref{sec:mp-space}), much larger than the search space of any existing mixed precision algorithm~\cite{wang2019haq,dong2020hawqv2,ant,zhao2024atom}.
The space is also irreducible.  Sensitivity within a single operator falls off a
cliff: most groups sit on a nearly error-free plain, while a small tail, orders
of magnitude more sensitive, carries essentially all of the operator's error
(Figure~\ref{fig:tolerance}).  A stream length shared per tensor or per layer is
therefore set by the worst group it covers, spending the tail's precision on the
whole plain; only a per-group assignment prices the plain and the tail
separately.

\noindent\textbf{Hardware challenge.} The \gls{sc} array design space has never
been formalized. Prior accelerators are individual design points rather than
instances of a parametrized family: uGEMM~\cite{ugemm} is fully parallel and must
be sized to the operand matrix, while uSystolic~\cite{usystolic} and
Cambricon-U~\cite{cambriconu} are systolic and pay a pipeline register and a
private accumulator in every \gls{pe}.
The cost is that stream generation,
single-bit staging, and per-stream accumulation---not the one-gate
multiply---set the area and switching power of a fixed-precision \gls{sc} array,
and under consistent full-system accounting leave it behind an equivalent
bit-parallel binary array (Section~\ref{sec:mot-overhead}).

To address these problems, we propose \sysname{}, the first \gls{sc} co-design
that allocates stream length per computation group, on an array whose
design space we formalize and search.
Its calibration algorithm runs offline in
two phases:
the first prices each group's reconstruction error and solves the initial
allocation in time linear in the number of groups rather than searching the
assignment space; the second spends a bounded number of end-to-end evaluations
fine-tuning a compact threshold table, which at runtime dispatches each group to
a length from its own input statistics, with no weight retraining and no online
search. Its architecture formalizes the \gls{sc} array as four axes---the
contraction terms $K$ unrolled into one dot product, the bits $M$ of one stream
generated in parallel, the inner tiles $N$ per \gls{pe}, and the array edge
length $P$---which contain every prior design as edge cases while exposing
configurations none of them could express. It identifies designs that amortize the
staging and accumulation costs dominating prior arrays, and on which early
termination executes every calibrated group length.

We make the following contributions:
  1) \textbf{A per-group mixed-precision framework} realizing
        precision-as-you-need execution: an offline calibration assigns each
        group its own stream length, spent through per-group early termination.
  2) \textbf{A design-space analysis of \gls{sc} systolic arrays} that
        isolates the register and accumulation overheads limiting prior
        accelerators and formalizes the $(K,M,N,P)$ space \sysname{} searches,
        with prior arrays as edge cases.
  3) \textbf{A dual-mode \gls{sc} architecture for mixed precision}: {one array executes both stochastic and bit-serial integer arithmetic, so the operators most sensitive to \gls{sc} noise run in integer mode without a separate core}, and {activation repacking places groups of similar stream length in the same tile, reducing the pipeline bubbles that unequal stream lengths create}.
  4) \textbf{A thorough evaluation of \gls{sc} mixed precision} across convolutional networks~\cite{howard2019mobilenetv3}, vision transformers~\cite{oquab2024dinov2}, diffusion transformers~\cite{peebles2023dit}, world models~\cite{zhou2025dinowm}, and large language models~\cite{yang2025qwen3,grattafiori2024llama3}, against {binary-parallel INT8, INT6, and INT4 arrays, bit-serial BitMoD,} and prior \gls{sc}~\cite{usystolic,cambriconu}, with \gls{rtl} synthesis and cycle-accurate simulation.
  5) \textbf{An open-source, scalable GPU kernel} for efficient end-to-end         accuracy emulation of \gls{sc} inference on large neural-network workloads.

The GPU kernel is available at
\url{https://github.com/CrucibleComputingGroup/scmp_kernels}.

\section{Background and Motivation}
\label{sec:background}
\label{sec:motivation}

\subsection{Quantization and Mixed Precision}
\label{sec:bg-quant}
\Gls{ptq} maps a floating-point tensor to integer codes under a per-group affine
transform~\cite{jacob2018quantization,nagel2021whitepaper}: a group $G_r$ shares a scale $s_r$ and zero point $z_r$, each
$x\in G_r$ is stored as the integer code $q=\lfloor x/s_r\rceil+z_r$, and
reconstructed as $s_r(q-z_r)$. Rounding bounds the local error by $s_r/2$, so the scale---fixed by
the group's dynamic range---controls fidelity directly.
Finer partitions shrink that range: per-tensor, per-row and per-group quantization~\cite{ant,olaccel,zhao2024atom,rouhani2023mx}.

Uniform quantization fixes one bit-width $b$ for every group~\cite{jacob2018quantization}. Mixed precision
instead chooses a level $b_g$ per \emph{computation group} $g$~\cite{wang2019haq,dong2020hawqv2}, which gives a
constrained allocation problem
\begin{equation}
 \min_{\{b_g\}}\;\mathcal{E}(\{b_g\})
 \quad\text{s.t.}\quad
 \sum_g C_g(b_g)\le B,
 \label{eq:mp-general}
\end{equation}
where $\mathcal{E}$ measures model degradation~\cite{dong2020hawqv2,frantar2023gptq}, $C_g$ is hardware cost, and $B$
is the inference budget. The hardware constrains Equation~\ref{eq:mp-general}
through its feasible set: a datapath fixes which levels $b_g$ exist at all,
before any allocator runs. Bit-parallel designs
instantiate every supported width spatially~\cite{tpu,tensorcore,bitfusion}. Bit-serial
designs reuse one datapath across widths and can vary $b$ per group, but still
expose only a small set of integer-bit operating
points~\cite{stripes,unpu,bitfusion,bitblade,chen2025bitmod}.

\subsection{Stochastic Computing}
\label{sec:bg-sc}
\Gls{sc} represents a real number by the empirical mean of a binary
sequence~\cite{gaines1969,alaghi2013survey,surveysc}.
A bipolar stream $Z(x)\in\{0,1\}^{L}$ of length $L$ encodes $x\in[-1,1]$ as
\begin{equation}
 z_\ell\sim\operatorname{Bernoulli}\!\left(\frac{x+1}{2}\right),
 \qquad
 \widehat{x}=\frac{2}{L}\sum_{\ell=1}^{L}z_\ell-1,
 \label{eq:sc-encoding}
\end{equation}
so $\mathbb{E}[\widehat{x}]=x$.
A \gls{sng} realizes this with a
comparator and a random integer generator~\cite{alaghi2013survey,ugemm}; decoding is a population count and
one affine map~\cite{apc_derandomizer,scconv_ren}.

\begin{figure}[t]
  \centering
  \begin{minipage}[b]{0.32\linewidth}
    \centering\includegraphics[width=\linewidth]{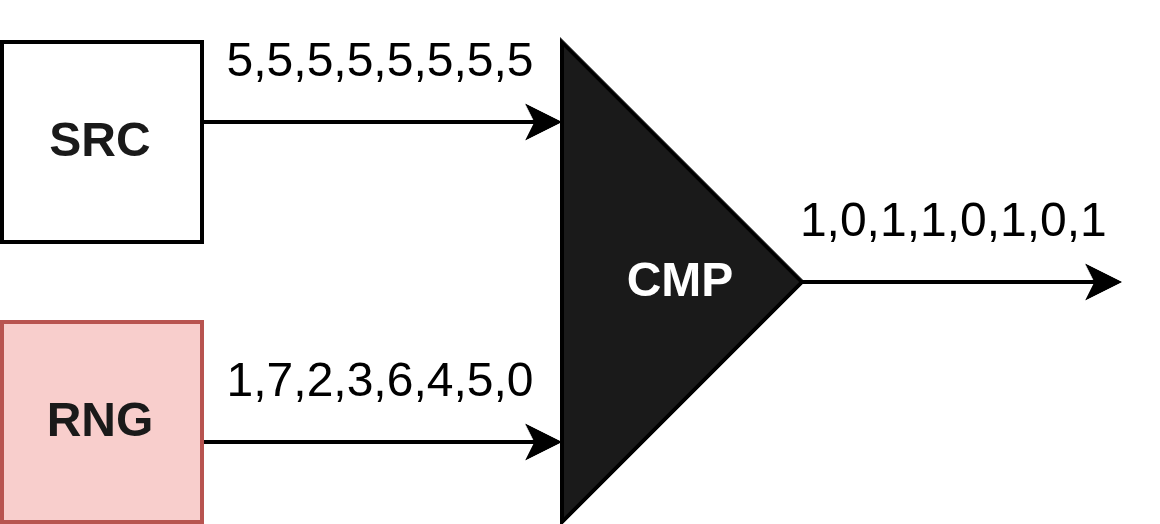}\\[2pt]
    {\footnotesize (a) Stream generation}
  \end{minipage}\hfill
  \begin{minipage}[b]{0.32\linewidth}
    \centering\includegraphics[width=\linewidth]{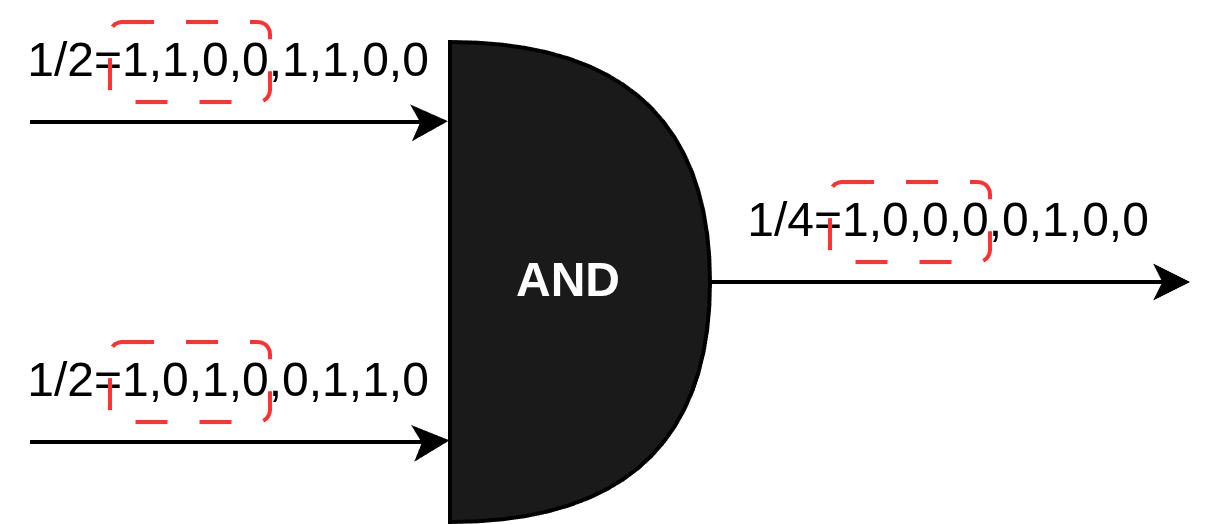}\\[2pt]
    {\footnotesize (b) Bitwise multiply}
  \end{minipage}\hfill
  \begin{minipage}[b]{0.32\linewidth}
    \centering\includegraphics[width=\linewidth]{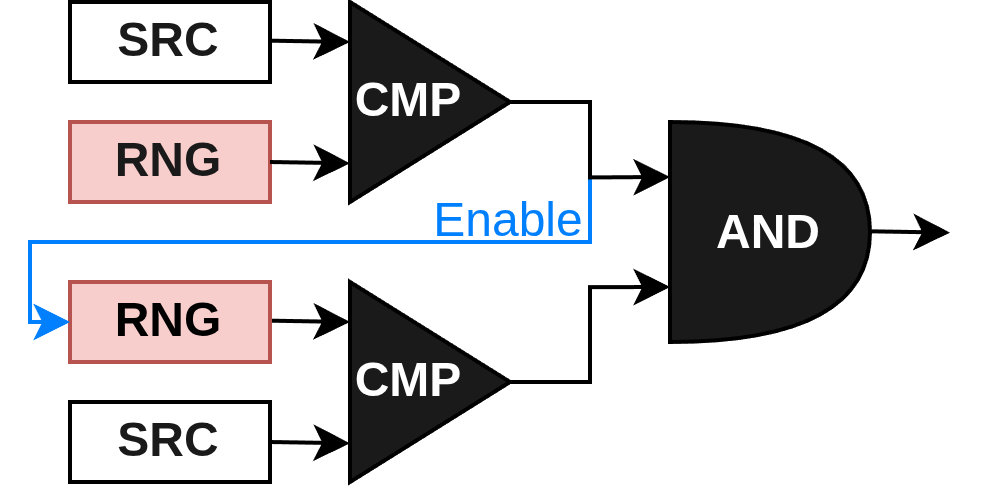}\\[2pt]
    {\footnotesize (c) C-BSG multiplier}
  \end{minipage}
  \caption{Stochastic-computing primitives. A comparator generates each stream;
  a single gate multiplies the operands; a popcount decodes the result. Early
  termination changes precision without changing the datapath.}
  \label{fig:scprim}
  \vspace{-2mm}
\end{figure}

The property that motivates \gls{sc} hardware is that multiplication costs one
gate. For two independent bipolar streams,
$p_\ell=2\operatorname{XNOR}(z^x_\ell,z^y_\ell)-1\in\{-1,+1\}$ satisfies
\begin{equation}
 \widehat{xy}=\frac{1}{L}\sum_{\ell=1}^{L}p_\ell,
 \quad
 \mathbb{E}[\widehat{xy}]=xy.
 \label{eq:sc-product}
\end{equation}
A $D$-term dot product therefore accumulates $D$ such gates per cycle and popcounts the result, with standard deviation $O(\sqrt{D/L})$ before rescaling.
Correlation between operand streams would void this guarantee and introduce
bias~\cite{alaghi2013correlation,kuncai,zexi}, so we use \gls{cbsg}~\cite{ugemm,usystolic}, which constructs the second
stream conditionally so that its joint distribution with the first factors at
every cycle as shown in Figure~\ref{fig:scprim}.

Stream length is consequently both a statistical and a hardware precision variable: error falls as $L^{-1/2}$ while the same one-bit datapath runs for $L$ cycles.
Unlike an integer bit-width, $L$ may be any positive integer, and stopping early at $L'<L$ yields a cheaper estimate from the same circuit without reconfiguration~\cite{alaghi2014fast,ugemm,earlyterm}.

Following uSystolic~\cite{usystolic}, \sysname{} streams a value's magnitude and
handles its sign separately, realizing the unipolar counterpart of
Equation~\ref{eq:sc-product} with an AND gate.
This halves the stream: a $b$-bit signed code carries $b-1$ magnitude bits, so full resolution needs $2^{b-1}$ cycles rather than $2^{b}$.
We quote \emph{nominal} lengths $L$ throughout---the bipolar length that resolves the same grid, so that a $b$-bit point is quoted as $L=2^{b}$---while the hardware executes $L/2$ cycles: nominal 256 deploys as 128, and the deployed ladder holds 128 selectable lengths.

\subsection{Stochastic Computing as a Dense Adaptive Quantizer}
\label{sec:bg-daq}
\label{sec:mot-fixedpoint}
Write $\mathcal{P}$ for a datapath's \emph{precision ladder}---the set of
precision levels it can actually run. A binary datapath supports
\begin{equation}
 \mathcal{P}_{\mathrm{bin}}=\{b_{\min},\ldots,b_{\max}\},
 \qquad C_{\mathrm{bin}}(b_a,b_w)\propto b_a b_w,
 \label{eq:binary-ladder}
\end{equation}
where $C_{\mathrm{bin}}$ is the cost of one operand-pair product in single-bit partial products.
That ladder is coarse: adjacent rungs differ by an entire bit, the code count
doubling from $2^b$ to $2^{b+1}$.
Bit-parallel designs are coarser still, since every rung needs its own multiplier hardware, so only a few levels---INT4, INT8 and FP16 is a typical set~\cite{tpu,tensorcore,bfloat16}---can coexist.

Bit-serial and bit-composable designs~\cite{stripes,unpu,bitfusion,bitblade,chen2025bitmod}
reuse one datapath across widths and can already vary that width per group, so
they achieve per-group adaptation. What they cannot do is place a rung between
two integers.
When a group's precision cliff (Section~\ref{sec:mot-tolerance}) falls between $b$ and $b+1$ bits, the allocator must buy the whole next bit, which by Equation~\ref{eq:binary-ladder} costs $(1+1/b)^2-1$: 31\% stepping from 7 to 8 bits and 78\% from 3 to 4.

The \gls{sc} ladder is instead $\mathcal{P}_{\mathrm{SC}}=\{2,4,\ldots,L_{\max}\}$ with $L_{\max}=256$, realized by one circuit at cost $C_{\mathrm{SC}}\propto L$ with effective width $b_{\mathrm{eff}}(L)\triangleq\log_2 L$.
Rungs are spaced $\log_2(1+2/L)$ apart, so the deployed ladder holds 128 selectable lengths where the integer ladder between 4 and 8 bits holds five.
Cost tracks the allocation linearly because
every cycle activates the same gates, so a group that terminates early pays
proportionally less on the same hardware. This makes \gls{sc} a \emph{dense
adaptive quantizer}.

The headwind is the exchange rate.
Counted in single-bit AND operations per \gls{mac}---one per binary partial product, one per \gls{sc} cycle---a binary multiply costs $b_ab_w$ while a stochastic one costs $L/2=2^{\max(b_a,b_w)-1}$.
\Gls{sc} buys precision exponentially where
binary buys it quadratically, and it is billed for the wider operand rather than
for the product.
Balanced, the comparison is $b^2$ against $2^{b-1}$, and the two cross near $6.32$
effective bits. Below the crossing the two arguments compound: at a $6.32$-bit
target \sysname{} runs $40$ deployed cycles while the integer ladder must round
up to 7 bits and spend $49$---the rounding penalty of the previous paragraph,
paid in cycles. Above it the order reverses, and the fractional rung that only
\gls{sc} can run is not free: $7.58$ bits ($L=192$) costs $96$ cycles against an
8-bit rung's $64$, so \sysname{}'s advantage at the top of its range comes from
the architecture of Section~\ref{sec:arch} rather than from the exchange rate.

\subsection{Error Tolerance and Per-Group Sensitivity}
\label{sec:mot-tolerance}
\label{sec:mot-grpsens}
\Gls{sc}'s premise is that neural networks tolerate the noise finite stream
length introduces. Prior \gls{sc} networks, from convolutional
designs~\cite{scconv_ren} to printed classifiers~\cite{bleier2021printedscnn},
show that inference accuracy survives stochastic arithmetic~\cite{xie2024ascendaccurateefficientendtoend,wang2025asl}. That tolerance is
also \emph{non-uniform}, along at least three axes: across \textbf{groups}, where a small population dominates a matrix multiply's
error budget~\cite{dettmers2022llmint8,zhao2024atom}; across \textbf{layers},
where early and late layers are more sensitive than intermediate ones~\cite{wang2019haq,dong2020hawqv2,wang2025asl}; and across
\textbf{iterations}, where in diffusion models the early, noisy steps tolerate
much more error than the final refining steps~\cite{kim2023earlystage,ho2020ddpm,jin2026precision}.

\begin{figure}[t]
  \centering
  \includegraphics[width=\linewidth]{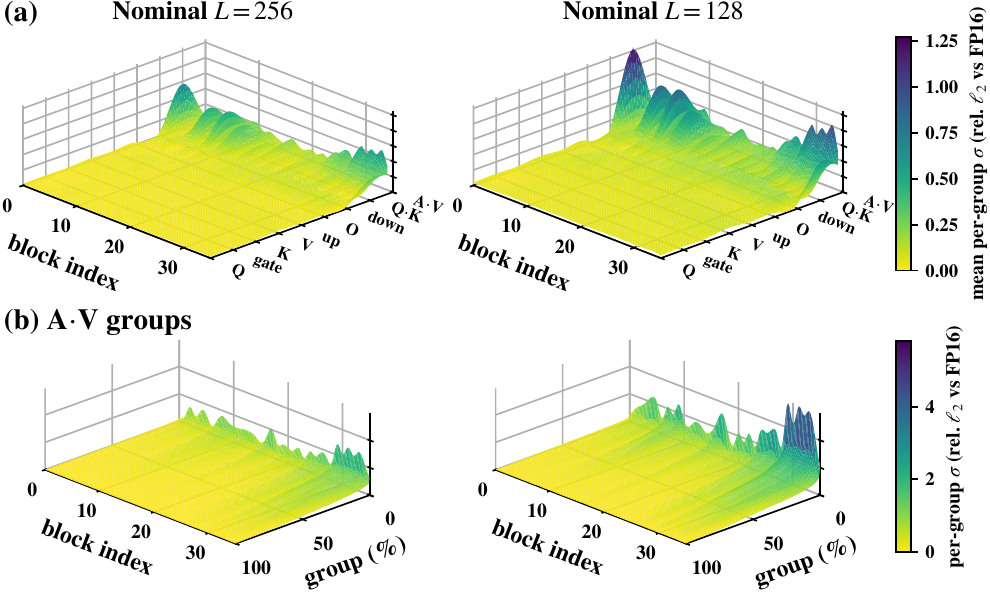}
  \caption{Error tolerance is non-uniform (Qwen3-4B~\cite{yang2025qwen3}). (a)~Mean per-group
  \gls{sc} reconstruction error~$\sigma$ (relative $\ell_2$ vs.\ FP16) for
  every operator and block:
  the attention products dominate---$Q{\cdot}K^{\top}$ in early blocks,
  $A{\cdot}V$ in late blocks---with the late down projection elevated and the
  remaining projections nearly free. (b)~Within a single operator
  ($A{\cdot}V$; each block's groups sorted by error), per-group error spans
  more than two orders of magnitude at either length: most groups form a
  flat, nearly error-free plain while a small tail of groups carries the
  ridge, so precision should be spent where sensitivity concentrates---per
  group, not per operator or per layer.}
  \label{fig:tolerance}
\end{figure}

The group axis is the finest of the three.
Within a single layer, sensitivity is \emph{cliffed} rather than spread: a handful of groups collapse the output when shortened while the rest are nearly free, so a per-tensor or per-layer average is cliff-blind and misprices the groups that dominate the error.
In modern language models, this sensitive population is concentrated in
attention as shown in Figure~\ref{fig:tolerance}, so a uniform or coarsely grouped stream length
starves the computations to which the model is most
sensitive~\cite{dettmers2022llmint8,xiao2023smoothquant,lin2024awq,zhao2024atom}. The
same heterogeneity recurs across families (\gls{dit}~\cite{peebles2023dit} and
\gls{cnn}~\cite{olaccel}).

A uniform stream length spends the same work on tolerant and sensitive regions,
wasting it on the former. Matching stream length to local sensitivity
avoids that waste, but only on hardware that can vary precision per group at
runtime---the dense adaptive-quantization property of
Section~\ref{sec:bg-daq}. \sysname{} provides such hardware, and the framework of
Section~\ref{sec:mp} spends longer streams only where sensitivity concentrates.

\section{The \sysname{} Mixed-Precision Algorithm}
\label{sec:mp}
Building on the dense ladder of operating points of Section~\ref{sec:bg-daq}
and the sharply non-uniform precision sensitivity of
Section~\ref{sec:mot-tolerance}, we propose a per-group mixed-precision
algorithm for \sysname{}.  Calibration emits no per-group assignment; it emits
a \emph{threshold table}, and each group's stream length is selected at
inference by comparing a cheap statistic of that group's operand against the
stored thresholds.
Calibration follows a coarse-to-fine workflow analogous to
training and fine-tuning: after
preparation fixes the integer backend and the protected channels, Phase~1
constructs an initial allocation from local reconstruction error and converts
it into the threshold table, and Phase~2 fine-tunes it with a bounded
number of end-to-end evaluations.
Algorithm~\ref{alg:calib} states the
procedure.

\subsection{Design-Space Formulation}
\label{sec:mp-space}

\paragraph{Computation groups} A \emph{computation group} is the smallest unit
that shares one stream length.  \sysname{} allocates at the granularity of
the quantization group of Section~\ref{sec:bg-quant}: 128 contiguous elements of
one operand vector, the same unit as BitMoD.
A group already
shares one quantization scale, so it is the natural unit at which to choose
precision.

\paragraph{Search-space formulation} Let $\mathcal{O}$ be the operators of the network, one per operator type per block, and $R_o$ the number of computation groups that operator $o\in\mathcal{O}$ presents.
Any group may take any of the 128 selectable stream lengths, so the assignment space $\Omega$
has size
\begin{equation}
 G=\sum_{o\in\mathcal{O}}R_o,
 \qquad
 |\Omega|=128^{G}.
 \label{eq:mp-groups}
\end{equation}
A 2048-token window of Qwen3-4B gives $G=20{,}054{,}016$ and
$|\Omega|\approx10^{4.23\times10^{7}}$.

By contrast, prior mixed-precision methods expose far smaller spaces
(Table~\ref{tab:mp-frameworks}).  Microscaling fixes one MX format per tensor;
BitMoD's two-bit selector picks one of four datatype variants per weight group;
\gls{asl} assigns each layer one of \AslChoices{} power-of-two lengths between
$2^{2}$ and $2^{10}$ cycles by offline grid search.

\begin{table}[t]
\centering
\caption{Comparison with prior mixed-precision designs.  \emph{Precision
options} is the number of formats or stream lengths one allocation unit may
take; energy efficiency is a qualitative rating.}
\label{tab:mp-frameworks}
\footnotesize
\setlength{\tabcolsep}{3pt}
\begin{tabular}{@{}lcccc@{}}
\toprule
\textbf{Framework} &
\shortstack{\textbf{MP}\\\textbf{unit}} &
\shortstack{\textbf{Precision}\\\textbf{options}} &
\shortstack{\textbf{Data}\\\textbf{format}} &
\shortstack{\textbf{Energy}\\\textbf{efficiency}} \\
\midrule
Microscaling \cite{rouhani2023mx} & Global & \textcolor{BrickRed}{\textbf{1}} & Block FP &
\textcolor{Orange}{\textbf{Medium}} \\
\midrule[0.25pt]
BitMoD \cite{chen2025bitmod} & Group & \textcolor{Orange}{\textbf{4}} & Custom INT/FP &
\textcolor{Orange}{\textbf{Medium}} \\
\midrule[0.25pt]
\gls{asl} \cite{wang2025asl} & Layer & \textcolor{Orange}{\textbf{\AslChoices{}}} & Unary stream &
\textcolor{ForestGreen}{\textbf{High}} \\
\midrule[0.25pt]
\textbf{\textit{\sysname{}} (Ours)} & \textbf{Group} &
\textcolor{ForestGreen}{\textbf{128}} &
\textbf{Unary stream} &
\textcolor{ForestGreen}{\textbf{High}} \\
\bottomrule
\end{tabular}
\end{table}
A space this large offers correspondingly large gains, but realizing them
demands an effective allocation algorithm.
\subsection{Calibration Preparation}
\label{sec:mp-partition}

Two steps prune the search space of Section~\ref{sec:mp-space} before the
systematic exploration begins.

\paragraph{Sensitive operator protection} Some operators are served badly by
every rung below the top of the ladder.
\sysname{} routes these to an ordinary integer quantizer instead { and executes them in the array's bit-serial integer mode, with no separate integer core (Section~\ref{sec:int-exec})}.
To identify them, calibration shortens one operator at a
time from the longest supported stream and scores it by its worst-case increase
in mean calibration loss.

\paragraph{Protected channels} Outlier-aware quantization isolates sparse,
large-magnitude values for higher-precision computation because they can
dominate low-precision error~\cite{olaccel}.
Following it, a calibration pass pins the most sensitive channels to a fixed long stream length; the remaining channels use the mixed-precision allocation.
\subsection{Phase 1: Initial Allocation}
\label{sec:mp-pricing}

Phase~1 constructs a budget-feasible allocation from local measurements alone.
It instantiates the mixed-precision problem of Equation~\ref{eq:mp-general} on the
\gls{sc} ladder: minimize the summed group errors $E_g(L_g)$ subject to the
compute budget, stated in per-\gls{mac} units as the \gls{mac}-weighted average
stream length
$\bar L_{\mathrm{MAC}}=\sum_g n_gL_g/\sum_g n_g\le L_{\mathrm{target}}$, where
$n_g$ is the number of \glspl{mac} in group $g$.  Candidate lengths come from an initial ladder
$\mathcal{L}_0$ of lengths $L_1>\cdots>L_{|\mathcal{L}_0|}$, each rung $L_k$ one
stream length in nominal cycles.

\paragraph{Pricing} At every candidate length, Phase~1 measures a group's
reconstruction error relative to the floating-point output of its own operator,
\begin{equation}
 \sigma_{g,k}=
 \frac{\|y_g-\widetilde y_g^{(k)}\|_2}
      {\max\!\left(\|y_g\|_2,\epsilon\right)},
 \label{eq:mp-sens}
\end{equation}
where $\widetilde y_g^{(k)}$ is the group output at rung $k$ and $\epsilon=10^{-8}$ guards against a vanishing denominator.
What the allocator can act on is not this
absolute error but how fast it grows as the stream shortens, so $E_g$ prices only
the increase below the longest candidate stream $L_1$:
\begin{equation}
 E_g(L_k)=\left[\max\!\left(0,\sigma_{g,k}-\sigma_{g,1}\right)\right]^2.
 \label{eq:mp-delta-sigma}
\end{equation}
Subtracting $\sigma_{g,1}$ discards error no shorter rung can remove, so a group
whose error is high but flat across the ladder is not paid for precision that
does not help it, and squaring what remains concentrates the budget at the
cliffs, where one more rung prevents the most avoidable error.

Measuring every group is unaffordable.
{Phase~1 measures a random sample of all groups in up to \SigmaSample{} operand
rows per operator call,
weighting it by the number of rows it stands in for.}
Measurements use the same \gls{sc} numerics as deployment.

\paragraph{Solving} The groups are coupled only by the budget: cycles spent on
one group are cycles another cannot have.  Instead of searching the assignment
space jointly, \sysname{} puts a single price $\lambda$ on one \gls{mac}-cycle
and lets each group independently take the rung whose error and cycle cost are
together cheapest:
\begin{equation}
 k_g(\lambda)=\arg\min_k
 \left(E_g(L_k)+\lambda n_gL_k\right).
 \label{eq:mp-price}
\end{equation}
Charge nothing and every group takes the longest rung; charge enough and every
group economizes.  A bisection on $\lambda$ between these extremes finds the
cheapest price at which the resulting assignment, $L_g=L_{k_g(\lambda)}$, meets
$L_{\mathrm{target}}$.  Each price tried costs one pass over the measured
sample.

\paragraph{From assignment to rule} This assignment depends on the calibration
input and cannot be stored, so Phase~1 converts it into a rule evaluable at
inference.
The rule \emph{ranks} the groups of an operator, so that the fixed fraction
of them---the operator's \emph{level
occupancy}---lands on the right groups.  For each operator, Phase~1 therefore
tries every candidate statistic of Section~\ref{sec:mp-runtime}, read in either
direction, and keeps the best.
\subsection{Phase 2: End-to-End Fine-Tuning}
\label{sec:mp-refine}

Phase~1 measures each group's error against the floating-point output of its own
operator, so it cannot see how that error propagates through the rest of the
model.
Phase~2 fine-tunes both against measured end-to-end
loss.

\paragraph{Refinement} Phase~2 proposes new versions of the rung values, the number of rungs, the split of the budget across operators, the protected stream length, and the lengths of individual computation groups.
Because the budget binds, a change that lengthens some groups is proposed together with the transfer that shortens others.
{A change to the ladder, the budget split or the protected length} is scored against the incumbent as a paired per-window loss difference on \WindowLen{}-token validation windows, and is accepted only when its improvement reproduces on windows the ranking never touched and exceeds the pooled noise scale.
{Group lengths are too numerous to choose by measured loss, so each group's squared partial-sum error at output $y_j$ is instead weighted by the squared next-token-loss gradient $(\partial\ell/\partial y_j)^2$, a diagonal Fisher proxy for Hessian sensitivity~\cite{dong2020hawqv2}, and one price per \gls{mac}-cycle (Equation~\ref{eq:mp-price}) spans all layers.}
{Lengths are non-decreasing in the normalized maximum magnitude, so the solution directly gives the thresholds.}

\begin{algorithm}[t]
\small
\caption{\sysname{} offline mixed-precision calibration.}
\label{alg:calib}
\begin{algorithmic}[1]
\REQUIRE model $\mathcal{M}$, calibration data $\mathcal{D}$, initial ladder
         $\mathcal{L}_0$, target $L_{\mathrm{target}}$, sweep budget
         $N_{\mathrm{sweep}}$, patience $p$
\ENSURE  deployable threshold table $\mathcal{T}^{*}$
\STATE \textbf{Preparation}
\STATE collect activation and weight statistics over $\mathcal{D}$
\STATE fix the {integer-mode operators} and the protected channels
\STATE \textbf{Phase 1: initial allocation}
\FORALL{sampled groups $g$ and rungs $k\in\{1,\ldots,|\mathcal{L}_0|\}$}
  \STATE measure $\sigma_{g,k}$ and the candidate dispatch statistics
\ENDFOR
\STATE find the lowest per-cycle price $\lambda$ at which the groups' best rungs
       average no more than $L_{\mathrm{target}}$
\STATE convert level
       occupancies into thresholds, giving the skeleton $\mathcal{S}_0$
\STATE \textbf{Phase 2: fine-tune with end-to-end loss}
\REPEAT
  \STATE propose refinement
  \STATE accept only if improvements pass validation
  \STATE regenerate the thresholds from the updated $\mathcal{S}$
\UNTIL{$N_{\mathrm{sweep}}$ sweeps are done or $p$ consecutive sweeps accept nothing}
\RETURN $\mathcal{T}^{*}$ regenerated from $\mathcal{S}$
\end{algorithmic}
\end{algorithm}

\paragraph{Calibration cost} The whole procedure runs offline.
Preparation costs \PrepGPUHours{} GPU-hours per model, and the Phase~1 measurement pass a
further \PhaseOneGPUHours{}.  Phase~2 spends on average \PhaseTwoEvals{}
end-to-end evaluations, or \PhaseTwoGPUHours{} GPU-hours, per model and compute
target.  This is paid once per deployment and amortized over every subsequent
inference.
\begin{figure*}[t]
  \centering
  \includegraphics[width=\textwidth]{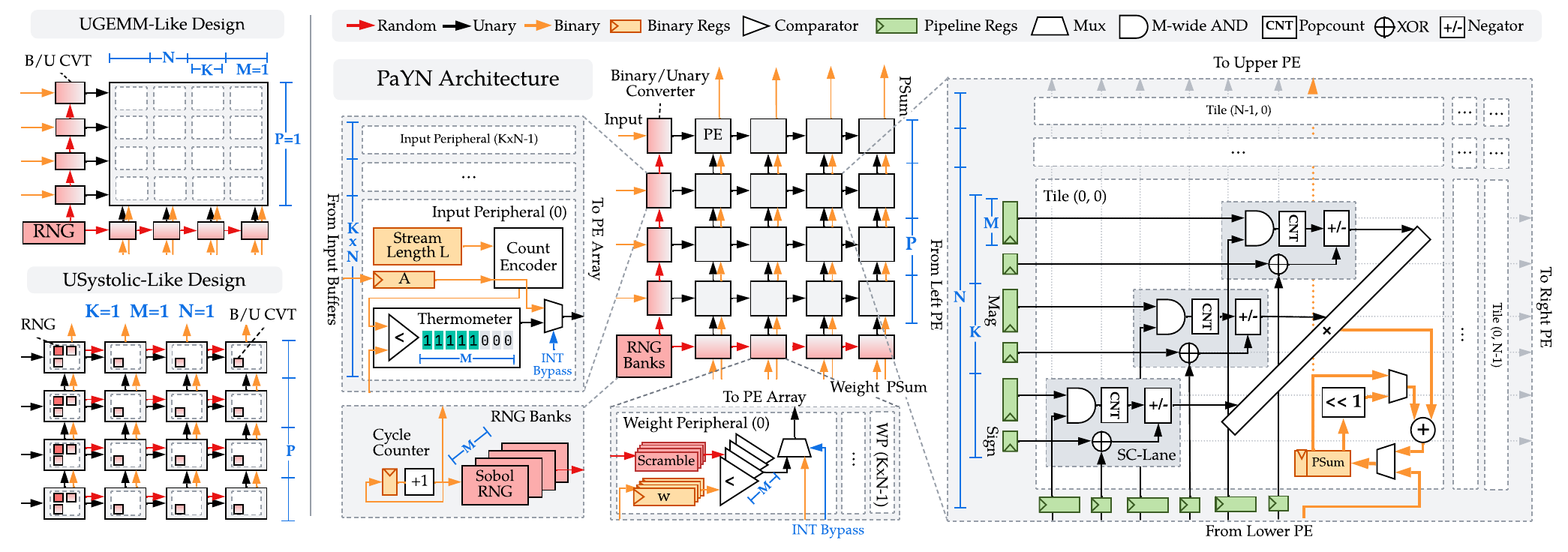}
  \vspace{-0.8cm}
  \caption{\sysname{} datapath and comparison against existing architectures. $M$ shared random-number generator banks and
  array-edge converters generate stochastic operand bundles for a $P\times P$
  systolic array. Each outer \gls{pe} contains an $N\times N$
  output-stationary inner tile array. An inner tile consumes $K$ contraction lanes,
  with $M$ stochastic samples per lane, and reduces their signed contributions
  into one stationary output. Representative
  prior arrays map to opposite boundary organizations in the \sysname{} $(K,M,N,P)$ design space.}
  \label{fig:arch}
\end{figure*}

\subsection{Runtime Dispatch}
\label{sec:mp-runtime}

Because a group's selected length depends on its input values, \sysname{} stores
no per-group assignment.  The calibrated table instead implements
\begin{equation}
 L_g=\phi_{o(g)}\!\left(m_{o(g)}(x_g)\right),
 \label{eq:mp-realize}
\end{equation}
where $x_g$ is the computation group's operand vector, $m_o$ the statistic calibration selected for operator
$o$, and $\phi_o$ its thresholds.  Calibration picks $m_o$ from three
candidates---maximum magnitude $\lVert x_g\rVert_\infty$, the $\ell_2$ norm
$\lVert x_g\rVert_2$, and the crest factor
$\lVert x_g\rVert_\infty/\lVert x_g\rVert_2$, which is large when a group's
magnitude concentrates in a few entries---together with the direction in which
the statistic is read, that is, whether a larger value selects a longer or a
shorter stream.

Relative thresholds can miss a group whose input falls far outside the calibrated range, so an escape gate promotes such a group to the longest stream when its normalized statistic exceeds $\mu_o+2\tau_o$, two standard deviations above that statistic's calibration mean.

Deployment therefore carries, per operator, one statistic and direction,
$|\mathcal{L}|-1$ thresholds and the pair $(\mu_o,\tau_o)$, and each decision
costs at most that many comparisons against constants fixed at calibration time.
The array of
Section~\ref{sec:arch} receives the selected length and terminates the stream
accordingly.

\section{\sysname{} Architecture}
\label{sec:arch}

\subsection{Overview}

The dense ladder enabled by \sysname{}'s mixed-precision algorithm is worth
having only if an \gls{sc} array is competitive at each fixed precision.
The stochastic multiply is the primitive operation, and the surrounding operations of
generating and moving streams, then accumulating their products, can cost more
than the multiplies themselves~\cite{usystolic,cambriconu,leanmetric}.
\sysname{} therefore organizes the datapath to amortize these surrounding costs while retaining local systolic links as the array scales.

Figure~\ref{fig:arch} shows the resulting two-level array. At the chip boundary,
two shared random-number banks and comparison-based converters produce $M$
stochastic bits for each binary magnitude while its sign remains a single bit.
The operand bundles move through a $P\times P$ systolic array: activations travel
east and weights travel south through registered, local links. Each outer
\gls{pe} contains an $N\times N$ output-stationary inner array, and each inner
tile consumes $K$ contraction terms with $M$ stochastic samples per term. The
complete array therefore evaluates $P^2N^2KM$ stochastic products per cycle.

\subsection{SC Array Design Space}
\label{sec:arch-space}

Prior \gls{sc} accelerators demonstrate two very different ways to parallelize
matrix computation. uSystolic~\cite{usystolic} unrolls computation
systolically, distributing single-bit work across an array of small
\glspl{pe}. uGEMM~\cite{ugemm} instead unrolls the matrix dimensions entirely
in space, using a SIMD-like parallel fabric to evaluate the matrix. These designs
establish useful endpoints, but prior work has not navigated the broader array
design space between and beyond them~\cite{cambriconu,xie2024ascendaccurateefficientendtoend,wang2025asl}. \Gls{sc} admits several independent forms
of unrolling---across stochastic samples, contraction terms, output tiles, and
systolic stages---and each trades stream-generation, register, accumulation,
reduction, and wiring costs differently.

We identify these structural axes and formalize the resulting $(K,M,N,P)$ design space. $K$ is the number of contraction terms reduced into one output update; $M$ is the number of stochastic samples generated and processed per term per cycle; $N$ is the row and column dimension of the output-stationary tile array inside a \gls{pe}; and $P$ is the row and column dimension of the outer systolic array. Separating these axes disentangles dot-product unrolling, stream unrolling, intra-PE operand reuse, and inter-PE scaling, exposing interior organizations whose tradeoffs can be searched explicitly.

Figure~\ref{fig:arch} also maps representative prior arrays into the formalized space. A uGEMM-like design~\cite{ugemm} sets $P=1$ and expands $K$ and $N$ toward the operand matrix. It shares stream generation and registers broadly, but global wiring and dense reduction limit its scale. A uSystolic-like design~\cite{usystolic} sets $K$ = $M$ = $N$ = $1$ and increases $P$. Its local links scale, but every stochastic product carries a pipeline-register and accumulator update. Cambricon-U changes the accumulator representation but retains the same per-stream array organization~\cite{cambriconu}. The common axes reveal these designs as boundary points whose complementary limits motivate the interior organization: amortize multiple products within a PE, then compose those PEs through a scalable systolic fabric.

\subsection{Amortizing Stochastic Overheads}
\label{sec:mot-overhead}

\begin{figure}[t]
  \centering
  \vspace{-0.15cm}
  \includegraphics[width=\columnwidth]{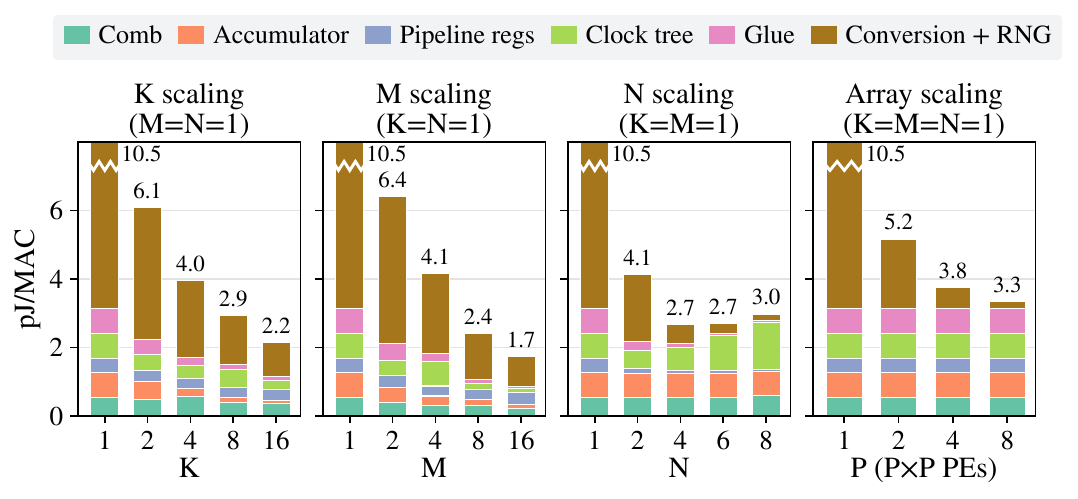}
  \vspace{-0.7cm}
  \caption{Power breakdown of the array-edge stream-generation peripheral and the
  core PEs, scaling individual parameters from a uSystolic-like design.}
  \label{fig:kmn_sweep}
\end{figure}

\begin{figure}[t]
  \centering
  \includegraphics[width=0.95\columnwidth]{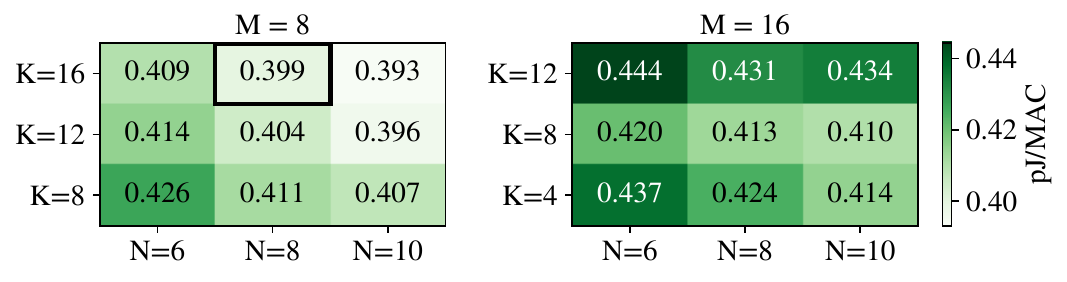}
  \vspace{-0.4cm}
  \caption{Post-layout energy per MAC across the joint $K$, $M$, and $N$
  search.}
  \label{fig:pe}
  \vspace{-2mm}
\end{figure}

Formalizing the space also identifies the optimization opportunities along each axis. Figure~\ref{fig:kmn_sweep} starts at a uSystolic-like corner and scales one inner-array parameter at a time. Increasing $K$ or $M$ lowers energy per MAC because more useful products share the accumulator, its register, and the clock and control activity that updates it. Increasing $N$ initially amortizes pipeline registers and glue across more output tiles, but the trend reverses as the $N\times N$ tile array's combinational logic, accumulator state, operand fanout, and wiring grow.

Each axis also introduces a different opposing cost. Larger $K$ widens the signed reduction and places more contraction lanes in the operand pipes. Larger $M$ widens every stochastic bundle and the random-number and conversion hardware that creates it. Larger $N$ obtains quadratic output reuse from linear edge state, but distributes each operand across a longer physical row or column. Larger $P$ amortizes the chip-edge peripheral across more PEs, while adding outer pipeline stages and systolic fill and drain latency. The one-dimensional rays establish the available amortization, but cannot select a configuration because these costs interact.

As Figure~\ref{fig:kmn_sweep} shows, stochastic stream generation is a major overhead of \gls{sc}.
Replicating a random-number generator and converter beside every multiplier would make their cost scale with the compute array~\cite{ugemm,usystolic}. \sysname{} instead generates streams only for operands entering the array. A square $P\times P$ fabric exposes $PNK$ activation magnitudes and $PNK$ weight magnitudes at its edges, each converted into an $M$-bit bundle. The comparison hardware therefore scales as $\mathcal{O}(PNKM)$, whereas the product work performed by the inner tiles scales as $\mathcal{O}(P^2N^2KM)$.

At the $K$ = $M$ = $N$ = $1$ corner, conversion and random-number generation consume a large share of power. Increasing $M$ does not remove that share: it raises product throughput, but it also instantiates additional random-number lanes and comparators. Increasing $P$, by contrast, reuses the generated edge streams across a two-dimensional core. Once $K$ and $N$ are also increased to the selected regime, each converted operand participates in enough inner-tile work that the peripheral becomes a small fraction of total power.

The remaining overheads are paid inside each PE. Operand-pipeline state scales as $\mathcal{O}(P^2NKM)$ but supplies $\mathcal{O}(P^2N^2KM)$ products, so its cost per product falls with $N$. Output-accumulator state scales as $\mathcal{O}(P^2N^2)$, while each update incorporates $KM$ products, so its cost per product falls with $K$ and $M$. These relations explain the roles of the three inner-array axes, but they are not an argument for unbounded unrolling: the same parameters enlarge reduction trees, operand buses, fanout, and routed capacitance. We therefore select them with a joint physical-design search.

\begin{figure}[t]
  \centering
  \includegraphics[width=\columnwidth]{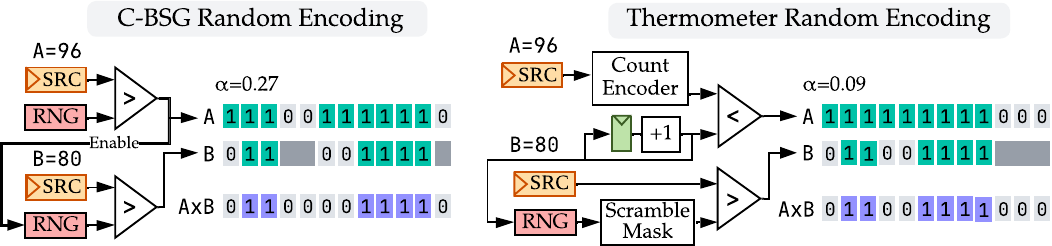}
  \vspace{-0.5cm}
  \caption{{Random and thermometer encoding of the same activation ($A$) and weight ($B$) magnitudes.
  Left: \gls{cbsg} advances $B$'s generator only when $A$'s bit is 1.
  Right: \sysname{} emits $A$'s ones first (Equation~\ref{eq:thermo}), so $B$'s generator runs freely, the product is unchanged, and $A$'s activity factor $\alpha$ falls.}}
  \label{fig:thermo_random}
\end{figure}

\begin{figure*}[t]
  \centering
  \subfloat[\sysname{} integer and \gls{sc} execution schedules.]{%
    \includegraphics[width=0.54\textwidth]{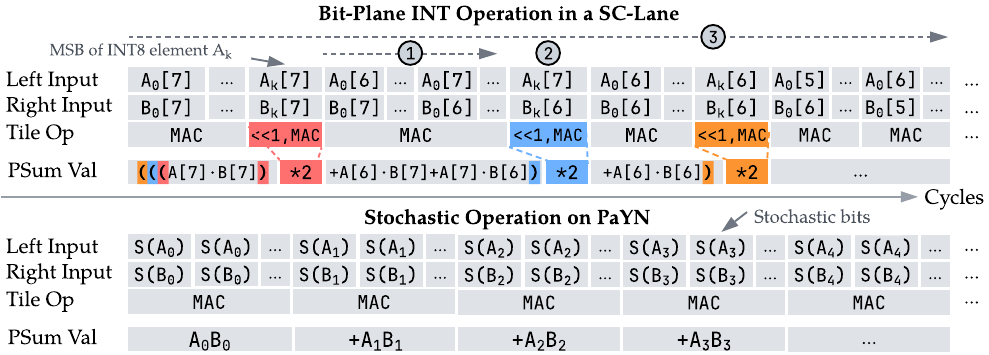}%
    \label{fig:binary-exec}%
  }
  \hfill
  \subfloat[\sysname{} activation repacking to improve utilization.]{%
    \includegraphics[width=0.44\textwidth]{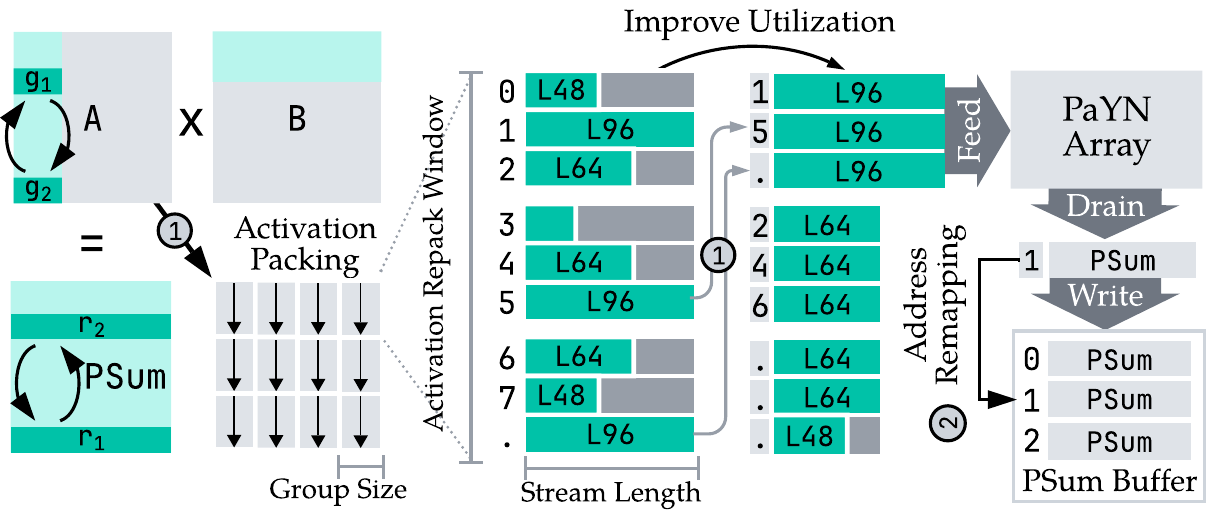}%
    \label{fig:packing}%
  }
  \caption{Features of the \sysname{} architecture.
  \textbf{{(a) \sysname{} integer execution.}} \textcircled{\scriptsize 1} Iterate over bit products along the reduction dimension; \textcircled{\scriptsize 2} shift up to restore weight before descending to lower bits; \textcircled{\scriptsize 3} iterate through bits from MSB to LSB.
  \textbf{{(b) \sysname{} Activation repacking.}} \textcircled{\scriptsize 1} \sysname{} packs rows by their assigned precision, reordering rows within an activation repack window by stream length; \textcircled{\scriptsize 2} \sysname{} restores chunks to their original order by reverse-indexing its PSum buffer. }
  \label{fig:breakdown}
\end{figure*}

\subsection{Inner-Tile Accumulation}
\label{sec:arch-K}
\label{sec:arch-N}

The right side of Figure~\ref{fig:arch} shows one output-stationary inner tile.
For output $(i,j)$ in stochastic cycle $t$, let
$\mathbf{a}_{i,k,t},\mathbf{w}_{j,k,t}\in\{0,1\}^{M}$ be the two magnitude
bundles for contraction lane $k$, and let
$s^a_{i,k},s^w_{j,k}\in\{-1,+1\}$ be their signs. The exact contribution is
\begin{equation}
 \Delta_{i,j,t}=
 \sum_{k=0}^{K-1}s^a_{i,k}s^w_{j,k}
 \operatorname{popcount}\!\left(
   \mathbf{a}_{i,k,t}\land\mathbf{w}_{j,k,t}
 \right).
 \label{eq:arch-tile-update}
\end{equation}
Each lane forms $M$ AND products and a local population count~\cite{apc_derandomizer,scconv_ren}. A conditional
negation applies the product sign, and an exact signed reduction adds the $K$
lane terms to the stationary output accumulator.

\subsection{\texorpdfstring{{Thermometer Activation Encoding}}{Thermometer Activation Encoding}}
\label{sec:rng-encoding}
\leavevmode{\sysname{} further reduces \gls{sc} energy by reordering each activation stream into a thermometer code.
Under \gls{cbsg} (Section~\ref{sec:bg-sc}), the weight's random-number generator advances only on samples where the activation bit is 1.
A stochastic product therefore counts the ones in the first $c_a$ samples of the weight stream, where $c_a$ is the number of ones in the activation stream.
It depends on the activation stream only through $c_a$, not on where those ones fall.
Similar to~\cite{thermo}, \sysname{} emits each activation stream as $c_a$ ones followed by zeros (Figure~\ref{fig:thermo_random}):}
\begin{equation}
 c_a=\sum_{\ell=1}^{L/2}\mathbf{1}[r^{a}_{\ell}<m_a],
 \qquad
 \tilde{z}^{a}_{\ell}=\mathbf{1}[\ell\le c_a],
 \label{eq:thermo}
\end{equation}
{where $m_a$ is the activation's binary magnitude and $r^{a}_{\ell}$ is the $\ell$-th value of its random sequence, so $c_a$ equals the ones count of the random encoding.
A count encoder computes $c_a$, and a comparator against a counter emits $\tilde{z}^{a}$.
Because the activation bit is 1 on exactly the first $c_a$ samples, the weight's generator can advance on every sample instead of on the activation bit.
Every product is therefore bit-exact with the random encoding.
A thermometer stream switches at most once, from 1 to 0, which lowers the activity factor $\alpha$ of the operand-pipeline registers that carry activations across the array, and with it their dynamic energy.}

\subsection{\texorpdfstring{{Integer Execution Mode}}{Integer Execution Mode}}
\label{sec:int-exec}
Since \sysname{}'s mixed-precision algorithm offloads sensitive operators to integer layers, the \sysname{} hardware also needs to support integer execution efficiently.
{Leveraging the existing bit-product and accumulation structure in \sysname{} PEs, we extend PaYN to also support precise integer execution in a bit-serial-like regime} leveraging the fact that n$\times$n-bit integer multiplication can be decomposed into:
\begin{equation}
A\times B=\sum_{i=0}^{n-1}\sum_{j=0}^{n-1} \underbrace{A[i]\times B[j]}_{\text{Bit-Product}}\times\underbrace{2^{i+j}}_{\text{Weight}}.
\label{eq:sc_int}
\end{equation}
Figure~\ref{fig:binary-exec} shows this bit-plane integer schedule on \sysname{} from the perspective of a single \gls{sc}-Lane.
{In integer operation mode, the random generators for \gls{sc} are bypassed; instead, raw bits from the binary sources are fed to the magnitude pipeline registers.}
\sysname{} organizes the reduction within an \gls{sc} lane, starting from the most significant bit (MSB) of elements within a GEMM reduction dimension $k$, whose weights are $2^{2n-2}$, and iterates across the entire reduction dimension, shifts up to supply a weight factor of $2$, then continues with the bit-products with weight $2^{2n-3}$.
Upon iterating through reductions of all weights, the initial products have been shifted up $2n-2$ times during the process, thus restoring their proper weight.

\subsection{\texorpdfstring{{Activation Repacking}}{Activation Repacking}}
\label{sec:act-repacking}

In systolic arrays, the data movement and computation must be synchronized to ensure correct execution.
\sysname{}'s mixed-precision algorithm adopts fine-grained per-group quantization that mixes bit streams of different lengths.
This creates two types of underutilization in the \sysname{} systolic array datapath.

(1) Residual Stream Length: Since $M$ stochastic bit samples are generated for a binary source every cycle, stream lengths that are not a multiple of $M$ leave some of the $M$ lanes idle.

(2) Row Imbalance: A ($K,M,N,P$) \sysname{} array requires $NP$ rows from the activation to be streamed in together.
{When groups across different rows are assigned imbalanced stream length, \sysname{} must execute at the highest stream length.}

\leavevmode{We introduce an activation repacking technique as shown in fig.~\ref{fig:packing} to reclaim high-utilization, leveraging the row-permutation equivariance of matrix multiplication}: For an arbitrary GEMM $\mathbf{A}\mathbf{B}=\mathbf{C}$ and row permutation function $p$, $p^{-1}(p(\mathbf{A})\mathbf{B})=\mathbf{C}$.

\leavevmode{Repacking reorders the rows of each window of $W=512$ rows so that the $NP$ rows streamed in
together have similar allocated stream lengths.
Activations stay in the global buffer in their original order, and a $\log_2(W)$-bit index per group gives
the source row of each packed position.
To pack, the next $NP$ rows of the packed order are read from the global buffer at their indexed rows and
written, in packed order, into an activation staging buffer that feeds the array.
To unpack, each row's partial sums, which leave the array $N$ output columns at a time, are collected in a
partial-sum staging buffer, and the complete row is written to the PSum-buffer row its index gives.
The activation staging buffer holds three sets of $NP$ rows (\RepackActStage{}) and the partial-sum staging
buffer two (\RepackPsumStage{}), with the indices of the rows in flight (\RepackDrainIdx{}).}

\begin{figure}[t]
  \centering
  \includegraphics[width=\columnwidth]{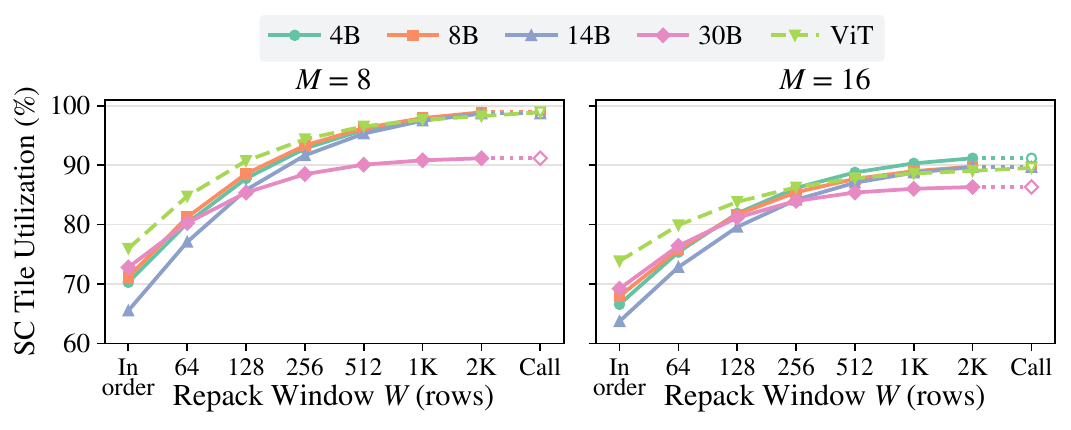}
  \vspace{-0.5cm}
  \caption{{\gls{sc} utilization of different models on \sysname{} datapath across repack windows and two M settings.}
  Repack windows allow for reclaiming underutilization due to imbalanced stream allocations.}
  \label{fig:sc_util}
\end{figure}

Figure~\ref{fig:sc_util} shows the resulting \gls{sc} utilization of the selected \sysname{} configuration on actual precision-allocation traces.
{Without repacking, \gls{sc} utilization is capped at near $70\%$, whereas with a 512 row window,
utilization across all models rises above $90\%$ for $M=8$.}
{The remaining gap comes from imperfect packing, where rows streamed in together still mix stream
lengths, and from residual stream length, which repacking does not address.}
$M=16$ suffers more from residual stream length and is hence less utilized, which inverts its raw power
advantage over $M=8$.
{Our hardware evaluations for \sysname{} account for both underutilization effects.}

\subsection{Selected Configuration}
\leavevmode{We jointly search for optimal $(K,M,N,P)$ selections based on the routed results and system-level utilization and mapping effectiveness, fig.~\ref{fig:pe} shows the heatmap around our selected $K=16, M=8, N=8, P_W=4, P_H=8$ configuration. Although $N=10$ offers slightly better raw power, we elect $N=8$ for its higher system-level performance.}

\section{Evaluation}
\label{sec:eval}

\subsection{Software Methodology}
\label{sec:method}

\paragraph{Workloads} We evaluate five model families to test generality:
semantic segmentation with a convolutional network
(LR-ASPP--MobileNetV3-Large)~\cite{howard2019mobilenetv3}; image classification with a vision transformer
(DINOv2 ViT-L/14)~\cite{oquab2024dinov2}; image generation with
a diffusion transformer (DiT-XL/2)~\cite{peebles2023dit}; visual world-model planning~\cite{zhou2025dinowm}; and language
modeling with Qwen3-4B, Qwen3-14B, Qwen3-30B-A3B, and Llama-3.1-8B~\cite{yang2025qwen3,grattafiori2024llama3}. We report each
family's standard end-task metric---segmentation mIoU, classification top-1
accuracy, generation quality (\gls{kid}/\gls{fid})~\cite{binkowski2018kid,heusel2017fid}, world-model task
performance, and language-model perplexity/{zero-shot ARC-Challenge accuracy}---alongside energy, area, and throughput.

\paragraph{Quantization and mixed-precision baselines} On the algorithm axis we compare FP16, per-group asymmetric and symmetric integer quantization~\cite{jacob2018quantization,nagel2021whitepaper}, BitMoD~\cite{chen2025bitmod}, uniform \gls{sc}, and \sysname{}'s per-group \gls{sc} mixed precision.
Every configuration quantizes both weights and activations; the weight-only BitMoD rows are labeled as such.

\sysname{} allocates precision on top of an existing \gls{ptq} pipeline.  For
the language models we adopt \gls{awq}~\cite{lin2024awq}.  For the diffusion transformer we adopt
QDiT~\cite{chen2024qdit}, the current state of the art for that family.
The convolutional workload uses symmetric per-row activation and per-output-channel weight quantization; the remaining two families use their standard integer \gls{ptq} front ends.

\paragraph{SC execution on GPU}
\label{sec:gpu_kernel}
Reporting model quality means executing  \gls{sc} matmuls on GPU.
We therefore implement the
\gls{cbsg} temporal-unary multiplier of Section~\ref{sec:bg-sc} as fused Triton
kernels~\cite{tillet2019triton}, roughly $95{,}000\times$ faster than direct CPU simulation.
One launch fuses quantization with the stream evaluation, which indexes a precomputed
cumulative-indicator table $T[b,\ell]=\mathbf{1}[r_\ell\le b]$ over a Sobol
sequence~\cite{sobol1967,joe2008sobol} and accumulates the bipolar estimator as tiled AND-and-popcount
operations.
Stream length is data rather than a compile-time constant: the kernel takes a per-group length vector
$\boldsymbol{\ell}\in\mathbb{Z}_{\ge 0}^{N}$ and stops group $i$ at
$\boldsymbol{\ell}_i$, so the per-group allocations run at different effective
precisions within a single matmul and without recompilation.
{
\paragraph{RTL--kernel correspondence}\label{sec:rtl_correspondance}The Triton kernels and the PaYN RTL implement the same architecture. Both use the same Sobol sequences, scrambling and C-BSG pairing.
Cycle-accurate \gls{rtl} simulation over 240 configurations confirmed that the \gls{rtl} matches the kernel bit-exactly.
}

\subsection{Model Quality}

\subsubsection{Language models}
\label{sec:eval-llm}
Table~\ref{tab:quality-llm} reports full-test WikiText-2~\cite{merity2017wikitext} perplexity{, scored on non-overlapping \WindowLen{}-token windows, and zero-shot ARC-Challenge accuracy} {on the full 1,172-question test set} for the four language models.
{Calibration uses the WikiText-2 training and validation splits.}
{No calibration step reads the test split. Selecting each variant on held-out training windows instead would
raise the reported perplexity by at most \LlmSelPremiumMax{}.}
Holding perplexity within $10\%$ of FP16, \sysname{} cuts stream compute relative to full-length ($L=256$) streams by \LlmComputeReduxFourB{} on 4B, \LlmComputeReduxLlama{} on 8B, \LlmComputeReduxFourteenB{} on 14B, and \LlmComputeReduxThirtyB{} on 30B.

The allocator, not the encoding alone, delivers these cuts: \sysname{} beats
uniform \gls{sc} in all \LlmSweepWins{} matched-target comparisons, its mean
advantage growing with budget pressure.
A uniform stream length is set by an operator's most sensitive group
and wasted on others; per-group allocation removes more of
that mismatch the tighter the budget.

Integer quantization offers far fewer operating points.  INT8 and INT6 degrade
perplexity little, but INT4 pays a heavy
penalty as activation outliers~\cite{dettmers2022llmint8,xiao2023smoothquant} dominate its sixteen-code
grid.  Section~\ref{sec:acc-perf} prices \gls{sc} and integer execution against
each other on energy, throughput, and latency.

\leavevmode{The calibrated tables transfer without recalibration.
Frozen at 6.58 bits, they hold perplexity at \LlmShiftXfpCFour{} of FP16 on C4 and \LlmShiftXfpCtx{} at 4096-token context, and \sysname{}'s reduction over uniform \gls{sc} stays at \LlmShiftGainCFour{} and \LlmShiftGainCtx{}.}
{On ARC-Challenge, \sysname{} retains at least \LlmArcMinXfp{} of FP16 accuracy in geometric mean across models at every budget; its mean relative accuracy gain over uniform \gls{sc} is \LlmArcGainRange{}.}

\textbf{{Ladder ablation:}}
{\sysname{} chooses each group's stream length from 128 options.}
{We restrict the allocations to coarser ladders for ablation: multiples of 16 (16 options), powers of two (5), and $\{16,256\}$ (2).}
{Perplexity rises as the ladder coarsens, by \LadderGapSixteen{}, \LadderGapFive{} and \LadderGapTwo{} on average, and by up to \LadderGapMax{} with two options.}
{These gaps show the benefit of a dense ladder that  \gls{sc} provides.}

\begin{table*}[t]
  \centering
  \caption{WikiText-2 perplexity ($\downarrow$) {and zero-shot
  ARC-Challenge accuracy ($\uparrow$)} under \gls{awq}~\cite{lin2024awq}, and
  \sysname{}'s gain over uniform \gls{sc}.}
  \label{tab:quality-llm}
  \footnotesize
  \setlength{\tabcolsep}{3pt}
  \begin{tabular*}{\textwidth}{@{\extracolsep{\fill}}llrrrrrr*{6}{r}@{}}
    \toprule
    & & \multicolumn{4}{c}{WikiText-2 PPL} & Mean & MP vs.
      & \multicolumn{4}{c}{{ARC-Challenge (\%)}} & {Mean} & {MP vs.} \\
    \cmidrule(lr){3-6} \cmidrule(lr){9-12}
    Bits & Method & 4B & 8B & 14B & 30B & $\times$FP16 & uniform
      & {4B} & {8B} & {14B} & {30B} & {$\times$FP16} & {uniform} \\
    \midrule
    16 & FP16 & 10.04 & 7.21 & 8.64 & 7.26 & 1.000 & ---
      & 89.3 & 81.7 & 92.4 & 95.1 & 1.000 & --- \\
    \midrule
    8 & INT8              & 10.00 & 7.21 & 8.62 & 7.23 & 0.997 & ---
      & 89.2 & 81.7 & 92.5 & 94.8 & 0.999 & --- \\
      & Uniform \gls{sc}  & 10.12 & 7.53 & 8.67 & 7.48 & 1.021 & ---
      & 87.0 & 80.5 & 92.1 & 93.5 & 0.984 & --- \\
    \addlinespace[1pt]
    $7.58$
      & Uniform \gls{sc}  & 10.32 & 7.70 & 8.68 & 7.66 & 1.039 & ---
      & 87.1 & 80.3 & 91.0 & 93.0 & 0.980 & --- \\
      & \sysname{} \gls{sc}-MP & {10.18} & {7.57} & {8.64} & {7.53} & {1.025} & \LlmMPMeanGainAtOneNinetyTwo{}
      & 88.7 & 81.0 & 92.4 & 94.2 & 0.994 & 1.4\% \\
    \addlinespace[1pt]
    7 & Uniform \gls{sc}  & 11.10 & 8.49 & 8.96 & 8.39 & 1.117 & ---
      & 85.2 & 76.8 & 89.8 & 90.9 & 0.955 & --- \\
      & \sysname{} \gls{sc}-MP & {10.31} & {7.64} & {8.70} & {7.63} & {1.036} & \LlmMPMeanGainAtOneTwentyEight{}
      & 88.2 & 81.1 & 92.3 & 94.0 & 0.992 & 3.9\% \\
    \addlinespace[1pt]
    $6.58$
      & Uniform \gls{sc}  & 12.02 & 9.78 & 9.20 & 9.06 & 1.212 & ---
      & 80.5 & 71.5 & 90.5 & 84.5 & 0.910 & --- \\
      & \sysname{} \gls{sc}-MP & {10.47} & {7.79} & {8.79} & {7.86} & {1.055} & \LlmMPMeanGainAtNinetySix{}
      & 86.3 & 78.9 & 91.7 & 93.7 & 0.977 & 7.5\% \\
    \addlinespace[1pt]
    $6.32$
      & \sysname{} \gls{sc}-MP & {10.77} & {8.03} & {8.90} & {8.09} & {1.082} & ---
      & 85.8 & 78.2 & 91.3 & 92.9 & 0.970 & --- \\
    \addlinespace[1pt]
    6 & INT6              & 10.05 & 7.30 & 8.68 & 7.28 & 1.005 & ---
      & 88.7 & 82.2 & 92.7 & 94.2 & 0.998 & --- \\
      & Uniform \gls{sc}  & 16.77 & 14.91 & 10.58 & 12.74 & 1.650 & ---
      & 67.9 & 54.1 & 85.8 & 75.9 & 0.781 & --- \\
      & \sysname{} \gls{sc}-MP & {11.19} & {8.28} & {9.08} & {8.58} & {1.123} & \LlmMPMeanGainAtSixtyFour{}
      & 86.1 & 75.2 & 91.0 & 91.4 & 0.957 & 23.1\% \\
    \addlinespace[1pt]
    4 & INT4              & 3778 & 9.27 & 11.33 & 9.55 & 5.373 & ---
      & 22.7 & 69.6 & 74.6 & 90.2 & 0.638 & --- \\
    \bottomrule
  \end{tabular*}

  {\footnotesize\raggedright $b$ labels a nominal stream length $L=2^b$.
  The integer mask is $h=20\%$.
  Bit labels give the target cost of the mixed-precision algorithm.
  {ARC accuracy is the percentage of correct answer-letter predictions over all 1,172 test questions for every row, using one forward pass per question and the frozen configuration of the corresponding PPL cell.}}
\end{table*}

\begin{figure}[t]
  \centering
  \includegraphics[width=\linewidth]{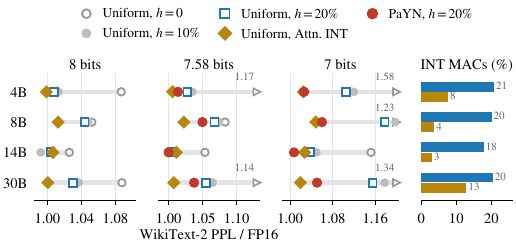}
  \vspace{-0.2cm}
  \caption{{WikiText-2 perplexity, normalized to FP16, of each integer partition at three \gls{sc} budgets, and the share of transformer-block \glspl{mac} the integer backend executes.}
  {Attn.\ INT runs $QK^\top$ and $AV$ on the integer backend and every projection in \gls{sc}.}}
  \label{fig:int-partition}
\end{figure}

\textbf{{Integer partition:}}
{Calibration routes a fraction $h$ of the operators to the integer backend, which executes \IntShareHTwenty{} of the block \glspl{mac} at $h=20\%$ (Figure~\ref{fig:int-partition}).}
The uniform \gls{sc} results isolate the effect of the mask: increasing $h$ generally improves perplexity.
All reported mixed-precision results use $h=20\%$.
{Weight-only designs such as BitMoD~\cite{chen2025bitmod} leave attention, whose operands are both activations, outside their precision choice.}
{Their \gls{sc} analogue, attention-INT, runs every projection in \gls{sc} and attention on the integer backend.}
{\sysname{} instead routes the most sensitive operators  to the integer backend, whether projections or attention.}
{With per-group allocation, \sysname{} comes within \PaynVsAttn{} of attention-INT, showing that \gls{sc} can serve attention as well as the projections.}

\begin{figure}[t]
  \centering
  \includegraphics[width=\linewidth]{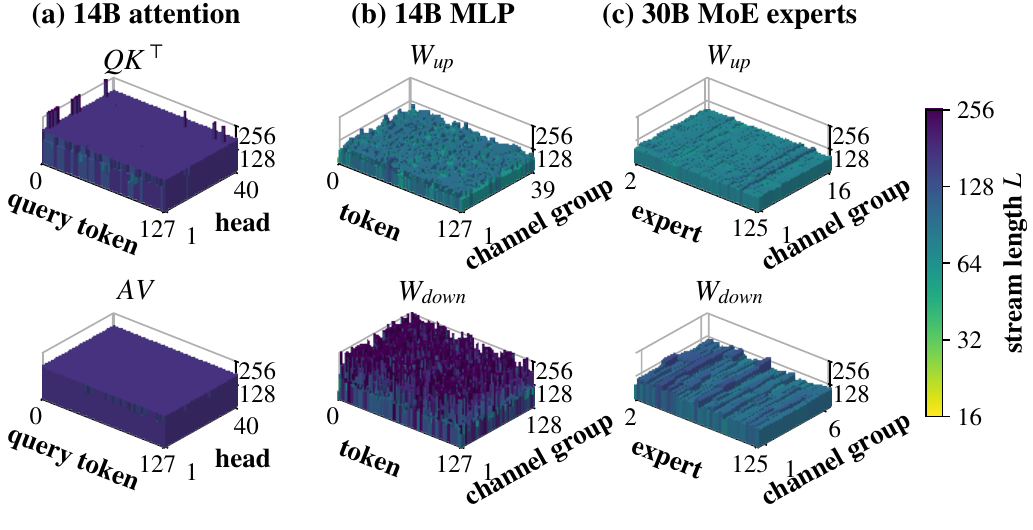}
  \caption{{Per-group stream lengths assigned by \sysname{} at
  6.32~bits.
  Each column is one computation group, kept in the order of its operand matrix; height and color give its stream length $L$.
  (a)~Qwen3-14B attention and (b)~\gls{mlp} of layer~22 on
  the first 128 tokens of a WikiText-2 window; an attention group is one query
  row of one head. (c)~Qwen3-30B-A3B layer~44, averaged over each expert's
  routed tokens, for the 41 experts that receive at least 512 tokens in four
  windows.}}
  \label{fig:groupmap}
\end{figure}

\textbf{Allocation patterns:} {Figure~\ref{fig:groupmap} shows the
allocation of one layer.
Attention leaves little room for mixed precision and must stay at high precision: both of its operands are computed at run
time, and activations carry outliers~\cite{dettmers2022llmint8,xiao2023smoothquant}. The \gls{mlp} leaves far
more room. The up projection $W_{up}$, which expands the hidden state into the
wider intermediate dimension, needs much less precision than the down
projection $W_{down}$, which maps it back. In \gls{moe} layers, allocation differs across experts. We leave a formal analysis of these patterns to
future work.}

\subsubsection{Diffusion transformer}

Table~\ref{tab:quality-dit} reports class-conditional generation with
DiT-XL/2~\cite{peebles2023dit} on ImageNet~\cite{russakovsky2015imagenet} at
$256{\times}256$ with 50 denoising steps.

Uniform \gls{sc} is indistinguishable from FP16 at \DitSatLen{} bits but collapses between 6 and 5 bits---\gls{kid} degrades \DitCliffFactor{} in a single rung---so the damage function is violently convex just below the tightest useful budget.
The resulting allocation places \DitCalibAtCliff{} of the MAC-weighted work at 5 bits, beyond the quality cliff.
With a convex damage function, any allocation that widens the spread at a fixed mean loses, and the local proxy prices the last rung far too cheaply to see it.

\begin{table}[t]
  \centering
  \caption{Class-conditional DiT-XL/2 generation on ImageNet $256{\times}256$; every arm, FP16 included, scores the same $n{=}2000$ indices.}
  \label{tab:quality-dit}
  \footnotesize
  \setlength{\tabcolsep}{3pt}
  \begin{tabular*}{\columnwidth}{@{\extracolsep{\fill}}rcccc@{}}
    \toprule
    & \multicolumn{2}{c}{\gls{kid}$\times10^{3}$ ($\downarrow$)}
    & \multicolumn{2}{c}{Recall ($\uparrow$)} \\
    \cmidrule(lr){2-3}
    \cmidrule(l){4-5}
    Bits & Uniform \gls{sc} & \sysname{} \gls{sc}-MP
         & Uniform \gls{sc} & \sysname{} \gls{sc}-MP \\
    \midrule
    FP16 & \multicolumn{2}{c}{3.49} & \multicolumn{2}{c}{0.202} \\
    \midrule
    8    & \phantom{00}3.31 & ---  & 0.210 & ---   \\
    7.58 & \phantom{00}3.41 & 3.12 & 0.211 & 0.198 \\
    7    & \phantom{00}3.05 & 2.89 & 0.208 & 0.222 \\
    6.58 & \phantom{00}2.95 & 3.44 & 0.218 & 0.236 \\
    6    & \phantom{00}8.48 & 7.17 & 0.254 & 0.254 \\
    5    & 161.26           & ---  & 0.105 & ---   \\
    \bottomrule
  \end{tabular*}
\end{table}

\subsubsection{Vision transformer}
Table~\ref{tab:quality-vision} reports ImageNet-1k~\cite{russakovsky2015imagenet}
top-1 accuracy for DINOv2 ViT-L/14~\cite{oquab2024dinov2} with a linear head
on a fixed 10,000-image
validation subset. PaYN consistently outperforms uniform SC at
matched compute budgets.
{At 6 bits, it improves top-1 accuracy from \VitSixUni{} to \VitSixMp{} without the integer mask, and from \VitSixUniMask{} to \VitSixPayn{} with the same $h=10\%$ mask.}
{The advantage narrows at higher precision, where uniform \gls{sc} is already close to saturation.}
These results show that per-group allocation is most useful near the low-precision accuracy cliff.

\begin{table}[t]
  \centering
  \caption{Vision-model quality ($\uparrow$) on a fixed 10,000-image
  ImageNet-1k validation subset and on all 3,837
  COCO-to-VOC~\cite{lin2014coco,everingham2010voc} validation images.}
  \label{tab:quality-vision}
  \footnotesize
  \setlength{\tabcolsep}{3.5pt}
  \begin{tabular*}{\columnwidth}{@{\extracolsep{\fill}}rccccc@{}}
    \toprule
    & & \multicolumn{2}{c}{SC only}
      & \multicolumn{2}{c}{With $h{=}10\%$ integer mask} \\
    \cmidrule(lr){3-4}
    \cmidrule(l){5-6}
    Bits & INT & Uniform & SC-MP & Uniform & \sysname{} SC-MP \\
    \midrule
    \multicolumn{6}{@{}l}{\textit{DINOv2 ViT-L/14~\cite{oquab2024dinov2}, ImageNet-1k top-1 accuracy (\%)}} \\
    \addlinespace[1pt]
    8                       & 85.96  & 85.57  & ---    & \textbf{85.77} & --- \\
    7                       & 85.90  & 83.74  & {85.00}  & 84.62  & {\textbf{85.13}} \\
    $6.58$                  & ---    & 82.75  & {84.18}  & {82.73}  & {\textbf{84.10}} \\
    6                       & 85.69  & 77.89  & {81.69}  & 80.84  & {\textbf{83.45}} \\
    {4}            & {80.49}  & ---    & ---    & ---    & --- \\
    \midrule
    \multicolumn{6}{@{}l}{\textit{LR-ASPP--MobileNetV3-Large, COCO-to-VOC segmentation mIoU (\%)}} \\
    \addlinespace[1pt]
    8                       & 59.55  & {58.17}  & ---    & {\textbf{58.31}} & --- \\
    $7.58$                  & ---    & {57.26}  & {58.65}  & {58.21}  & {\textbf{58.43}} \\
    7                       & 59.01  & {53.60}  & {57.35}  & {54.23}  & {\textbf{57.18}} \\
    $6.58$                  & ---    & {46.36}  & {56.58}  & {47.64}  & {\textbf{56.75}} \\
    6                       & 56.46  & {13.79}  & {49.04}  & {33.17}  & {\textbf{51.35}} \\
    \bottomrule
  \end{tabular*}

\end{table}

\subsubsection{Convolutional network}
Table~\ref{tab:quality-vision} reports semantic-segmentation
mIoU for LR-ASPP--MobileNetV3-Large~\cite{howard2019mobilenetv3}. The benefit of mixed precision
is particularly large for this workload near its low-precision
failure boundary.
{At 6 bits, \sysname{} improves mIoU from \CnnSixUni{} to \CnnSixMp{} without the integer mask, and from \CnnSixUniMask{} to \CnnSixPayn{} with the same $h=10\%$ mask.}
{As the stream budget increases, the gap narrows.}
PaYN therefore preserves substantially more segmentation quality when a single uniform stream length can no longer protect the most sensitive groups.

\subsubsection{Video world model}
Table~\ref{tab:quality-worldmodel} reports action-conditioned
video prediction with IRASim-XL/2~\cite{zhu2024irasim} on the Bridge~\cite{walke2023bridgedata} evaluation
split.
{\sysname{} improves over uniform \gls{sc} at every fractional budget on all three metrics at once, by up to \WmMpGainMax{} \gls{psnr}, and the gain grows as the budget tightens.}
{At 7.58 bits it exceeds uniform \gls{sc} at 8 bits, and at 6.58 bits it exceeds uniform \gls{sc} at 7 bits.}

Taken together, across language, diffusion, vision, and world-model
workloads, PaYN effectively preserves end-task quality near the
low-precision cliff, where uniform SC begins to fail, while often
approaching neighboring integer operating points. Section~\ref{sec:acc-perf} further
evaluates how these quality gains translate into energy, throughput,
and latency.

\begin{table}[t]
  \centering
  \caption{IRASim-XL/2 video prediction, PNDM-50~\cite{liu2022pndm}; every
  arm scores the same $n{=}10$ Bridge evaluation trajectories.}
  \label{tab:quality-worldmodel}
  \footnotesize
  \setlength{\tabcolsep}{2pt}
  \begin{tabular*}{\columnwidth}{@{\extracolsep{\fill}}rccccccccc@{}}
    \toprule
    & \multicolumn{3}{c}{PSNR $\uparrow$}
    & \multicolumn{3}{c}{SSIM~\cite{wang2004ssim} $\uparrow$}
    & \multicolumn{3}{c}{Latent L2 $\downarrow$} \\
    \cmidrule(lr){2-4}
    \cmidrule(lr){5-7}
    \cmidrule(l){8-10}
    Bits & INT & Unif. & \sysname{} & INT & Unif. & \sysname{} & INT & Unif. & \sysname{} \\
    \midrule
    {FP32} & \multicolumn{3}{c}{{24.14}} & \multicolumn{3}{c}{{0.8127}} & \multicolumn{3}{c}{{0.2408}} \\
    \midrule
    8    & {24.12} & {24.02} & --- & {0.8122} & {0.8057} & --- & {0.2407} & {0.2418} & --- \\
    7.58 & --- & {23.83} & \textbf{{24.21}} & --- & {0.8007} & \textbf{{0.8074}} & --- & {0.2497} & \textbf{{0.2335}} \\
    7    & {24.10} & {23.48} & --- & {0.8109} & {0.7910} & --- & {0.2406} & {0.2503} & --- \\
    6.58 & --- & {23.47} & \textbf{{23.88}} & --- & {0.7857} & \textbf{{0.7952}} & --- & {0.2492} & \textbf{{0.2397}} \\
    6.32 & --- & {23.19} & \textbf{{23.62}} & --- & {0.7765} & \textbf{{0.7863}} & --- & {0.2597} & \textbf{{0.2435}} \\
    6    & {24.06} & {22.82} & --- & {0.8041} & {0.7680} & --- & {0.2413} & {0.2711} & --- \\
    \bottomrule
  \end{tabular*}
\end{table}

\subsection{Hardware Evaluation Methodology}
\label{sec:acc-perf}

\begin{figure*}[t]
  \centering
  \includegraphics[width=\textwidth]{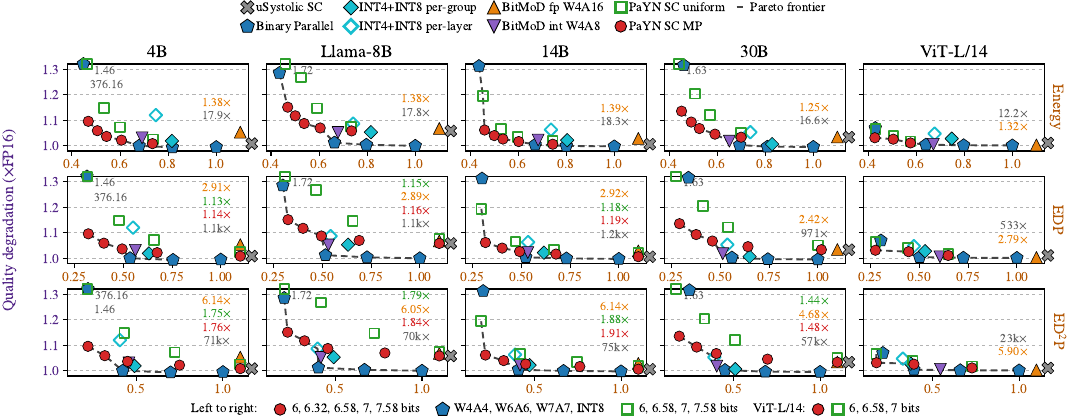}
  \vspace{-0.2cm}
  \caption{{WikiText-2 and ImageNet-1k quality--cost trade-offs for 4B, Llama-8B, 14B, 30B, and ViT-L/14.}
  {Quality is normalized to FP16 (perplexity for LLM, or top-1 accuracy for ViT), and on-chip energy (top), \gls{edp} (middle), and} {\gls{ed2p} (bottom)} {are normalized to each model's binary-parallel INT8 array.}
  {Binary-parallel baselines include INT4, INT6,} {INT7,} {INT8 and INT4+INT8 mixed precision, synthesized from \gls{rtl}.}
  {INT4+INT8 per-group restricts \sysname{}'s 6.58-bit per-group allocation to INT4 and INT8 at equal compute, and per-layer assigns one width per layer, INT8 to the most sensitive layers, at the same average bit width.}
  {uSystolic~\cite{usystolic} is the state-of-the-art \gls{sc} systolic array, and we run \sysname{}'s 7.58-bit mixed-precision allocation on it (7 bits on ViT).}
  {On the language models, \sysname{} runs its integer-mask operators as W6A6, encodes its \gls{sc} operands in 7-bit sign-magnitude, and restricts stream lengths to multiples of 16.}
  {The key below the panels identifies every operating point: within a family, cost grows with precision, so its points appear from left to right in the listed order, including points pinned to an edge (W$n$A$n$ is the INT$n$ array).}
  Points beyond an axis limit are pinned to the edge and annotated.}
  \label{fig:tradeoff}
\end{figure*}

\begin{figure}[t]
  \centering
  \includegraphics[width=\columnwidth]{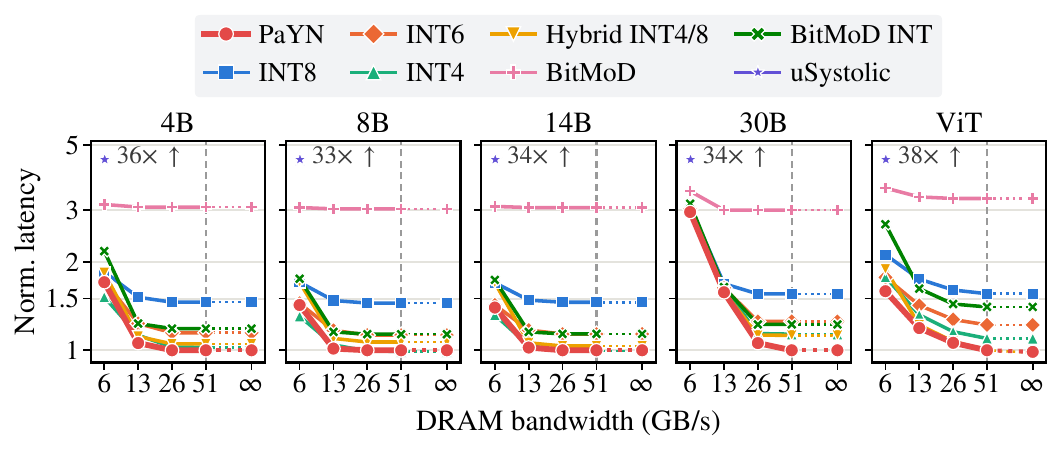}
  \vspace{-0.7cm}
  \caption{{Prefill latency against DRAM bandwidth, normalized per model to \sysname{}'s latency at the
  51.2\,GB/s used throughout (dashed line).
  \sysname{} is shown at its 6-bit budget.
  With unlimited bandwidth (dotted segment) no design is more than
  2\% faster. uSystolic is 33--38$\times$ slower and is drawn off scale.}}
  \label{fig:dram_bw}
\end{figure}

\paragraph{Accelerator baselines} We compare against two versions of conventional bit parallel {INT4/INT6}/{INT7}/INT8 baselines:
a weight-stationary array and a dataflow-matched
output-stationary array~\cite{tpu,chen2017eyeriss} with the same accumulator organization as \sysname{}.
{The INT4+INT8 mixed-precision accelerator (Hybrid INT4/8 in Table~\ref{tab:array_spec}) is the output-stationary INT8 array with an added INT4 mode at twice the throughput, evaluated with per-layer and per-group width assignments~\cite{hawq,atom,mixllm}.}
We also compare against uSystolic~\cite{usystolic} and the integer (W4A8) and floating point (W4A16) BitMoD configurations~\cite{chen2025bitmod} {at near-iso area}.

\begin{figure}[t]
  \centering
  \includegraphics[width=\columnwidth]{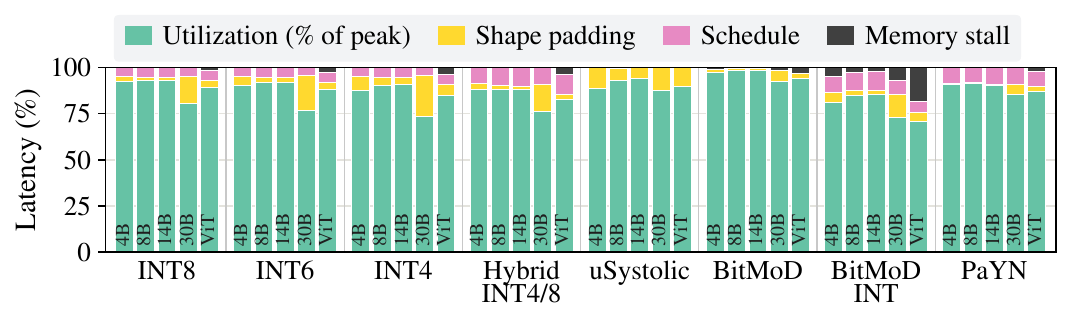}
  \vspace{-0.7cm}
  \caption{{Latency breakdown across arrays of the mappings generated across models and architectures.}}
  \label{fig:mapping}
\end{figure}

\paragraph{Hardware characterization} We implement \sysname{} and all baselines in SystemVerilog.
We synthesize components with Synopsys Design Compiler and place and route with Cadence Innovus
in a TSMC 22\,nm 7-track A7/SVT library at 0.80\,V and 400\,MHz. We then estimate power of the
designs post-extraction with back-annotated workload-driven activity from gate-level simulations, using PrimeTime.
Table~\ref{tab:array_spec} shows the array specifications used in the evaluation.
\paragraph{System characterization} For workload-level energy, we use Timeloop~\cite{parashar2019timeloop} and Accelergy~\cite{wu2019accelergy}
to evaluate power and latency. Compute energy is looked up from the component characterization.
Accelergy and CACTI~\cite{muralimanohar2009cacti} model the on-chip memories (a 1\,MB global buffer and a 128\,KB partial-sum buffer) and a 128\,B/clock DRAM at 51.2\,GB/s with LPDDR4-level 8\,pJ/bit.
Table \ref{tab:array_spec} lists the array configurations used in our workload evaluations.
To show that the comparison reflects the architectures fairly rather than how well each one is mapped, Fig.~\ref{fig:mapping} breaks every design's latency into time spent at peak compute and the underutilization.
{Every design reaches 71–99\% of its peak (30 of 40 bars at or above 85\%), and no design is held back by memory bandwidth, so the energy and latency differences we report cannot be attributed to mapping artifacts.}
\paragraph{{DRAM bandwidth}}
\leavevmode{All designs share one 51.2\,GB/s DRAM interface.
For an array of \sysname{}'s size this bandwidth is generous: it places \sysname{}'s roofline ridge at 128\,OP/B,
against 306--1,121\,OP/B for current GPUs and TPUs, and in prefill no design is more than 2\% faster with
unlimited bandwidth (Fig.~\ref{fig:dram_bw}).
The bandwidth therefore does not create \sysname{}'s advantage: against W6A6, \sysname{} at 6 bits takes \BwLatencyVsWsix{} of the latency at 51.2\,GB/s and \BwEnergyVsWsix{} of the on-chip energy at every bandwidth from 6.4\,GB/s to unlimited.
On bandwidth-limited systems, such as batch-one decode, where every weight is fetched for each generated token,
latency is set by the bytes fetched, and \sysname{} reduces energy only.}

 \begin{table}[t]
\centering
\caption{\leavevmode{Iso-area array-level comparison.}}
\label{tab:array_spec}
\providecommand{\opsep}{\,\rule[-0.4ex]{0.6pt}{2ex}\,}
\scriptsize
\setlength{\tabcolsep}{2.5pt}
\begin{tabular}{@{}l r lllll@{}}
\toprule
Design & mm$^2$ & \multicolumn{5}{l}{Operating Points (mW\,\opsep\,GMAC/s)} \\
\specialrule{\lightrulewidth}{\aboverulesep}{0pt}
\sysname{} & \multirow{2}{*}{1.241}
  & \cellcolor{gray!12}\rule{0pt}{1.9ex}$T{=}128$
  & \cellcolor{gray!12}\rule{0pt}{1.9ex}$T{=}64$
  & \cellcolor{gray!12}\rule{0pt}{1.9ex}$T{=}32$
  & \cellcolor{gray!12}\rule{0pt}{1.9ex}$T{=}16$
  & \cellcolor{gray!12}\rule{0pt}{1.9ex}{INT8} \\
(This work) & & 335\opsep819 & 393\opsep1638 & 498\opsep3277 & 622\opsep6554 & {681\opsep1589} \\
\multirow{2}{*}{Native INT(3)} & 1.25--
  & \cellcolor{gray!12}\rule{0pt}{1.9ex}INT8
  & \cellcolor{gray!12}\rule{0pt}{1.9ex}INT6
  & \cellcolor{gray!12}\rule{0pt}{1.9ex}INT4 & & \\
& 1.31 & 845\opsep2048 & 693\opsep2662 & 477\opsep3072 & & \\
Hybrid& \multirow{2}{*}{1.295}
  & \cellcolor{gray!12}\rule{0pt}{1.9ex}INT8
  & \cellcolor{gray!12}\rule{0pt}{1.9ex}INT4 & & & \\
INT4/8& & 905\opsep2048 & 772\opsep4096 & & & \\
BitMoD & \multirow{2}{*}{1.234}
  & \cellcolor{gray!12}\rule{0pt}{1.9ex}i8$\times$i8
  & \cellcolor{gray!12}\rule{0pt}{1.9ex}i6$\times$i8
  & \cellcolor{gray!12}\rule{0pt}{1.9ex}i4$\times$i8
  & \cellcolor{gray!12}\rule{0pt}{1.9ex}i2$\times$i8 & \\
INT-Only & & 684\opsep1434 & 710\opsep1911 & 737\opsep2867 & 800\opsep5734 & \\
\multirow{2}{*}{BitMoD} & \multirow{2}{*}{1.269}
  & \cellcolor{gray!12}\rule{0pt}{1.9ex}i8$\times$f16
  & \cellcolor{gray!12}\rule{0pt}{1.9ex}i6$\times$f16
  & \cellcolor{gray!12}\rule{0pt}{1.9ex}f4$\times$f16 & & \\
& & 524\opsep461 & 544\opsep614 & 545\opsep922 & & \\
\multirow{2}{*}{uSystolic} & \multirow{2}{*}{1.221}
  & \cellcolor{gray!12}\rule{0pt}{1.9ex}$T{=}128$
  & \cellcolor{gray!12}\rule{0pt}{1.9ex}$T{=}64$
  & \cellcolor{gray!12}\rule{0pt}{1.9ex}$T{=}32$
  & \cellcolor{gray!12}\rule{0pt}{1.9ex}$T{=}16$ & \\
& & 272\opsep19.2 & 273\opsep38.4 & 273\opsep76.8 & 273\opsep154 & \\
\bottomrule
\end{tabular}
\end{table}

\paragraph{{Repacking overhead}}
\leavevmode{\sysname{} results include activation repacking (Section~\ref{sec:act-repacking}). Its staging buffers,
modeled like the other on-chip memories, add \RepackSram{} (\RepackSramShare{} of on-chip memory). With the index
reads, they add \RepackEnergyAll{} of \sysname{}'s on-chip energy, and the index adds \RepackIdxShare{} to
activation storage.}

\begin{figure}[t]
  \centering
  \includegraphics[width=\columnwidth]{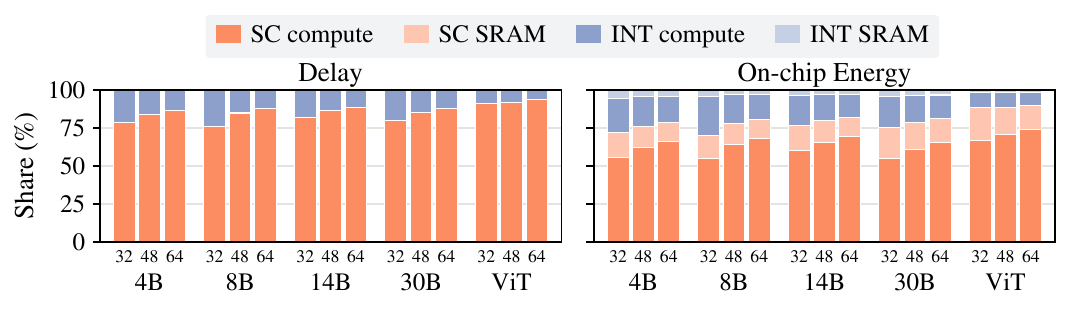}
  \vspace{-0.7cm}
  \caption{{Latency and energy breakdown of \gls{sc} and INT operations across full model executions.}}
  \label{fig:sc_int_breakdown}
\end{figure}

\paragraph{\gls{sc} Integer Breakdown}
Figure~\ref{fig:sc_int_breakdown} shows the breakdown between \gls{sc} and INT operators within model traces.
As stream lengths decrease, the portion of \gls{sc} energy decreases, while INT operations take an increasing share of on-chip energy.
{\sysname{} results combine \gls{sc} and INT layers to present a full model comparison against baselines.}

\paragraph{Accuracy--efficiency trade-offs}
Fig.~\ref{fig:tradeoff} {compares all four language models and ViT-L/14 in energy, \gls{edp}, and} {\gls{ed2p}}.
The lower-left region is the better trade-off, and dashed lines show the Pareto frontiers.
{On 14B at 6.58 bits, \sysname{} reaches} \TradeoffMidPPL{} {of FP16 at} \TradeoffMidEDP{} {of the binary-parallel INT8 baseline's \gls{edp}.}
{Llama-8B reaches} \TradeoffLlamaPPL{} {of FP16 perplexity at} \TradeoffLlamaEnergy{} {energy and} \TradeoffLlamaEDP{} {\gls{edp} relative to its INT8 baseline.}
{W6A6 holds FP16-level perplexity at \TradeoffIntSixEnergy{} of INT8 on-chip energy.}
{Integer precision, however, moves in whole-bit steps, and W4A4 raises perplexity to at least \TradeoffIntFourXfp{} of FP16.}
{\sysname{}'s stream-length budgets fill this gap, and its 6- to 6.58-bit points lie on the energy and \gls{edp} frontiers of every model.}
{At 6.58 bits it spends \TradeoffPaynVsIntSixEnergy{} less energy and \TradeoffPaynVsIntSixEDP{} less \gls{edp} than W6A6 at \TradeoffPaynMidXfp{} of FP16, and at 6 bits it holds \TradeoffPaynLowXfp{} of FP16 with about W4A4's energy.}
{At \sysname{}'s 6.58-bit compute, INT4+INT8 mixed precision reaches \TradeoffIntMixGroupXfp{} of FP16 with per-group widths and \TradeoffIntMixXfp{} with one width per layer, but \sysname{} spends \TradeoffPaynVsIntMixEnergy{} less energy than either.}
{\sysname{} and W6A6 are both on the frontier, and neither dominates the other.}
{At 6 and 6.32 bits, \sysname{} spends \TradeoffPaynVsIntSixEnergyAll{} less energy and \TradeoffPaynVsIntSixEDPAll{} less \gls{edp} than W6A6, for \TradeoffPaynVsIntSixPPL{} higher perplexity.}
{\Gls{ed2p} counts delay twice, and \sysname{}'s delay grows with stream length.}
{Its 6- and 6.32-bit points therefore stay on the \gls{ed2p} frontier of every language model, \TradeoffPaynVsIntSixEdtwop{} below W6A6.}
{W7A7 joins the frontier between W6A6 and INT8: it lowers W6A6's perplexity by \TradeoffIntSevenVsSixPPL{} for \TradeoffIntSevenVsSixEnergy{} more energy.}
{Against W7A7, \sysname{} at 6 and 6.32 bits spends \TradeoffPaynVsIntSevenEnergy{} less energy, \TradeoffPaynVsIntSevenEDP{} less \gls{edp} and \TradeoffPaynVsIntSevenEdtwop{} less \gls{ed2p}, for \TradeoffPaynVsIntSevenPPL{} higher perplexity.}
At iso-compute budget, per-group mixed precision beats uniform \gls{sc}, so the saving comes from
spending cycles where the reconstruction error is reducible, not from short
streams alone.
\section{Conclusion}
\label{sec:conclusion}
We propose \sysname{}, an algorithm--hardware co-design that uses \gls{sc} to
make arithmetic precision temporal: one datapath exposes 128 selectable stream
lengths, and every computation group takes its own. A two-phase offline
calibration allocates stream length per group under a compute budget and emits a
compact threshold table from which inference selects each group's length, with
no retraining and no online search. The \sysname{} array, drawn from a design
space we formalize and search, amortizes the stream-staging registers and
per-stream accumulators that dominate prior \gls{sc} designs and terminates each
group's stream at its selected length.
{On language models,} \sysname{} improves perplexity over uniform \gls{sc} at every {matched target}; holding perplexity within 1.10$\times$ of FP16, it cuts stream compute by \LlmComputeReduxRange{}.
{On 14B, at} \TradeoffMidPPL{} of FP16, {it reaches a} \TradeoffEDPGain{} \gls{edp} reduction over a binary-parallel INT8 array.
{At 6.58 bits, it spends \TradeoffPaynVsIntSixEnergy{} less on-chip energy than a W6A6 integer array on all four language models, at \TradeoffPaynMidXfp{} of FP16 perplexity.}


\section*{\glsentryshort{ai} Use}
AI tools supported the software development for this work.
We also used them to polish the paper's wording and presentation.
We did not use AI to generate ideas, figures or results.

\end{document}